\documentclass[12pt]{article}
\usepackage{amsmath}
\usepackage{graphicx,psfrag,epsf}
\usepackage{enumerate}
\usepackage{natbib}
\usepackage{url}  
\usepackage{mathtools}
\newcommand{\blind}{0}

\usepackage{algorithm}
\usepackage{algorithmic}
\usepackage[title]{appendix}
\usepackage{enumitem}
\usepackage{amsfonts}
\usepackage{graphicx,psfrag,epsf,textcomp}
\usepackage{enumerate}
\usepackage{amssymb,bm}
\usepackage{tikz}
\usepackage{flexisym}
\usepackage{caption}
\usepackage{subcaption}
\usepackage{soul}
\usepackage{color}
\soulregister{\cite}7
\soulregister{\ref}7
\usepackage{longtable}
\usepackage{array}  
\usepackage{booktabs} 
\usepackage{multirow} 

\usepackage{textcomp}
\usepackage{amsthm}
\newtheorem{thm}{Theorem}

\newtheorem{cor}{Corollary}

\newtheorem{prop}{Proposition}

\newtheoremstyle{myrem}{\medskipamount}{\medskipamount}{\normalfont}{}{\scshape}{.}{1em}{}

\theoremstyle{myrem}

\usepackage{keyval}
\makeatletter
\define@key{setpar}{left}[0pt]{\leftmargin=#1}
\define@key{setpar}{right}[0pt]{\rightmargin=#1}
\define@key{setpar}{both}{\leftmargin=#1\relax\rightmargin=#1}
\makeatother

\def\xkp1{X^{k+1}}
\def\xkm1{X^{k-1}}

\usepackage[font=small,tableposition=top]{caption}

\DeclareCaptionLabelFormat{andtable}{#1~#2  \&  \tablename~\thetable}
\DeclareCaptionLabelFormat{andfigure}{#1~#2  \&  \figurename~\thefigure}

\usepackage{xcolor}	 
\definecolor{mygreen}{RGB}{44,85,17}
\definecolor{myblue}{RGB}{17,44,85}
\definecolor{mybrown}{RGB}{85,75,17}
\definecolor{myred}{RGB}{85,17,44}

\begin{document}
\def\spacingset#1{\renewcommand{\baselinestretch}%
{#1}\small\normalsize} \spacingset{1}

\if0\blind
{
	\title{\bf Factor-based Tensor Sequence Change Point Detection }
  \author{
  Bing-Yi Jing\\Shenzhen Loop Area Institute,\\
  School of Artificial Intelligence, The Chinese University of Hong Kong, Shenzhen, \\
  Xinbing Kong\\
    School of Statistics and Data Science, Southeast University,\\
  Ya Wang \thanks{Corresponding author.}\\
    Department of Statistics and Data Science, \\Southern University of Science and Technology,\\
    and\\ 
    Qing Yang \\
    Department of Mathematics, Hong Kong University of Science and Technology\\     
  }
  \date{}
  \maketitle
} \fi

\if1\blind
{
  \bigskip
  \bigskip
  \bigskip
  \begin{center}
    {\LARGE\bf Factor-based Tensor Sequence Change Point Detection }
\end{center}
  \medskip
} \fi

\bigskip
\begin{abstract}
With the increasing amount of tensor sequence data in the Big Data Era, tensor factor models have garnered significant attention as a powerful tool for high-dimensional tensor data analysis. However, existing studies often overlook the time variation in loading matrices over long time spans, thereby limiting their applicability to real-world datasets. To address this issue, we propose a novel method called Factor-based Tensor Sequence Change Point Detection (F-TSCPD). F-TSCPD reformulates structural changes in the loading matrices of the tensor factor model as changes in the covariance structure of the pseudo tensor factors. It enables the detection of multiple changepoints and accommodates structural breaks in both the factor loadings and the number of latent factors. Furthermore, we establish the consistency of the estimated number and locations of changepoints under general conditions, providing a sharper upper bound on the mis-localization error of the changepoints. Numerical studies demonstrate that F-TSCPD significantly improves the estimation accuracy of changepoints. Empirical analyses further show that F-TSCPD successfully reveals the underlying changes in real-world trading and portfolio data that align well with economic recession periods.
\end{abstract}

\noindent%
\vfill

\newpage
\spacingset{1.8} 

\section{Introduction}
\label{sec:intro}
With advances in data collection capabilities, tensor time series data is becoming increasingly common across various fields, including economics (\cite{tran2017tensor}), engineering (\cite{bi2018multilayer,li2024dynamic}), neuroimaging research (\cite{sun2017store,zhou2013tensor}), and more. Tensor factor models, as a powerful tool for summarizing important information in such datasets, have garnered significant attention in many applications (e.g., \cite{yu2019robust,chen2021factor,barigozzi2022statistical,barigozzi2023robust,han2022rank,han2024tensor,zhang2025tucker}). However, existing tensor factor models typically assume that the structure of the factors and loading matrices remains fixed over time. This assumption may not be suitable for real-world data that features time variation over extended temporal scales. Therefore, incorporating structural changes in the tensor factor model is crucial for better understanding the dynamic nature of the data.

Recent research on structural changepoint detection has primarily focused on vector and matrix factor models. To name a few, \cite{chen2015estimating} and \cite{cheng2016shrinkage} propose least-squares and shrinkage-based methods for detecting breakpoints, respectively. \cite{baltagi2017identification} develops a least-squares estimator based on the second moments of the estimated pseudo-factors. In a multiple changepoint setting, \cite{ma2018estimation} combines segmentation procedures with adaptive fused group lasso, while \cite{barigozzi2018simultaneous} utilizes the wavelet transformation to convert second-order structure changes into mean changes for detection. \cite{duan2023quasi} proposes a quasi-maximum likelihood (QML) estimator, and \cite{bai2024likelihood} introduces a likelihood ratio (LR) test for the existence of structural breaks in the factor loading matrix. In the context of matrix factor models, \cite{he2024online} presents an online detection methodology for changepoints, stating that structural breaks result in an increase in spiked eigenvalues in the second moment matrix of the data. Despite these advancements, there is a lack of studies on structural changepoint detection for tensor factor models.

A naive approach for detecting changepoints in tensor factor models is to vectorize the tensor observations and then apply the changepoint detection methods designed for vector factor models. However, this vectorization process destroys the intrinsic multidimensional structure, neglects the inter-dimensional correlations, and results in a loss of interrelation information among modes (\cite{yu2022projected,chen2023statistical,he2024online,zhang2025tucker}). Alternatively, one may unfold the tensor observations into a matrix and apply the changepoint detection method proposed by \cite{he2024online}. However, \cite{he2024online} does not account for rotation changes, a type of structural break that has been considered in the vector factor model literature (e.g., \cite{duan2023quasi,bai2024likelihood}). Moreover, the method in \cite{he2024online} applies a randomized procedure to the estimated eigenvalues to construct a normally distributed sequence, making it sensitive to tuning parameters. To address these limitations, we propose a novel method for change point detection of tensor sequence data with underlying factor structures, named Factor-based Tensor Sequence Change Point Detection (F-TSCPD).

F-TSCPD leverages the fact that a factor model with a breakpoint in factor loadings is observationally equivalent to a model with constant loadings but additional pseudo-factors (\cite{han2015tests, bai2016structural, duan2023quasi}). Moreover, F-TSCPD is developed based on the Kronecker covariance structure assumption for tensor factors, commonly used in tensor data analysis to reduce the dimensionality of the parameter space (\cite{zhou2014gemini,he2014graphical,zhu2018multiple,min2022fast,cai2025matrix}). As stated in Section \ref{sec:method}, this structure ensures that the pseudo tensor factors exhibit a piecewise separable covariance. Therefore, the task of estimating the changepoint in factor loadings can be reformulated into estimating the covariance changes of pseudo tensor factors. To capture these changes, we employ the Pruned Exact Linear Time (PELT) method proposed by \cite{killick2012optimal} to minimize the penalized quasi-likelihood cost function on the estimated pseudo-factors.

The main contribution of this paper can be summarized as follows:
\begin{itemize}
	\item  We present the first study on the detection of multiple changepoints in tensor sequence data with underlying factor structures. Our method allows for structural breaks in both the factor loadings and the number of latent factors, enabling the detection of three distinct types of changes: augmentation changes, emergence or disappearance of factors, and rotation changes. Additionally, it accommodates both synchronous and asynchronous break patterns, allowing different modes to undergo distinct structural changes either simultaneously or at different time points.

	\item Theoretically, we establish the convergence of the estimated number and locations of changepoints. Distinct from the consistency result of PELT for the mean setting in \cite{tickle2020parallelization} where the data are assumed to be multivariate normal, our theoretical results hold under non-Gaussian settings. Moreover, the upper bound on the mis-localization error of the changepoints is reduced from $\mathit{O}(\lceil (\log(T))^{1+\alpha} \rceil)$ to $\mathit{O}( \lceil (\log \log(T))^{1+\alpha} \rceil)$ for some $\alpha>0$.
	
	\item Finally, experiments on three real-world datasets across different dimensions and temporal scales demonstrate the advantages of our proposed method. In particular, our analysis of the World Wide Trading data and the Fama-French 25 portfolio dataset successfully identifies six out of eight changepoints, which align with the National Bureau of Economic Research (NBER) recession periods.

\end{itemize}

The rest of the paper is organized as follows. Section \ref{sec:method} introduces the model setup and changepoint localization method. We explore the theoretical properties in Section \ref{sec: theory}. Section \ref{sec: sim} and \ref{sec: real data} present extensive simulations and real data applications to demonstrate the advantages of the proposed method. Section \ref{sec:conc} provides our conclusions and discussions.

\noindent \textbf{Notation:}
For a real number $a$, $\lceil a \rceil$  and $\lfloor a \rfloor$ denote the smallest integer greater than or equal to $a$ and the largest integer less than or equal to $a$, respectively. $[a]$ denotes the set $\{1,2,\ldots,a\}$ for a positive integer $a$. For a matrix $A$, let $A^\top$ be the transpose of $A$, $rank(A)$ be the rank of $A$. Let $\|A\|_{\max }$ be the maximum absolute value of the entries of a matrix. $\|A\|$  and $\|A\|_F$ are the matrix $L_2$-norm and the Frobenius norm of $A$. Let ${I}_{k}$ be the identity matrix with dimension $k\times k$. For a $D$th-order tensor observation $\mathcal{X} \in \mathbb{R}^{p_1\times p_2\times \cdots \times p_D}$, let $\mathcal{X}_{i_1,\ldots,i_D}$ denote the $(i_1,\ldots,i_D)$-th entry of $\mathcal{X}$. Following Kolda and Bader (2009), the mode-$d$ product of $\mathcal{X}$ with a matrix $A \in \mathbb{R}^{\tilde{p}_d \times p_d}$ is a $D$th-order tensor of size $ p_1 \times \cdots \times p_{d-1} \times \tilde{p}_d \times p_{d+1} \times \cdots \times p_D $, denoted by $\mathcal{X} \times_d A $. Element-wise, $(\mathcal{X} \times_d A)_{i_1 \cdots i_{d-1} j i_{d+1} \cdots i_D} = \sum_{i_d=1}^{p_d} \mathcal{X}_{i_1 \cdots i_d \cdots i_D} A_{j i_d}.$ Let $p=\prod_{d=1}^Dp_d$ and $p_{-d}=p/ p_d$. Similarly, the mode-$d$ unfolding matrix $mat_d(\mathcal{X})$ is a $p_d \times p_{-d}$ matrix by assembling all $p_{-d}$ mode-$d$ fibers as columns of the matrix. Specifically, $vec(\mathcal{X})$ denotes the vectorization of $\mathcal{X}$ into a vector in $\mathbb{R}^p$ formed by stacking mode-$1$ fibers of $\mathcal{X}$ in the order of modes $2, \ldots, D$. For a sequence of tensor observations $\{\mathcal{X}_t\}_{t=1}^T$, let $\mathcal{X}_{t_1:t_2}= \{\mathcal{X}_{t_1+1},\ldots,\mathcal{X}_{t_2}\}$ denote the subset of tensor observations within the time interval $t_1+1 \leq t \leq t_2$.

\section{Methodology}
\label{sec:method}
In this section, we first reformulate structural changes in the factor loadings as variations in the covariance structure of the pseudo tensor factors (Section \ref{Model_Setup}), and then present the method for estimating both the number and locations of changepoints (Section \ref{CPD_alg}).

\subsection{Model Setup}
\label{Model_Setup}
Let $\mathcal{X}_1, \mathcal{X}_2, \ldots, \mathcal{X}_T$ be a sequence of $D$th-order tensor observations, where each $\mathcal{X}_t \in \mathbb{R}^{p_{1} \times \cdots \times p_{D}}$ for $ t \in [T]$. Consider the following tensor factor model, which allows for $R_0$ structural breaks in the factor loading matrices, occurring at locations $0< T_1^{*} < \cdots < T_{R_0}^{*} < T$:  
\begin{equation}
\label{model_def}
    \mathcal{X}_{t} =\left\{\begin{array}{ll}
\mathcal{F}_t\times_1 {A}_1^{(1)} \times_2 \cdots \times_D {A}_D^{(1)}+\mathcal{E}_t & \text { for } t=1, \ldots, T_1^{*}\\
\mathcal{F}_t\times_1 {A}_1^{(2)} \times_2 \cdots \times_D {A}_D^{(2)}+\mathcal{E}_t & \text { for } t=T_1^{*}+1, \ldots, T_2^{*} \\
\vdots & \\
\mathcal{F}_t\times_1 {A}_1^{(R_0+1)} \times_2 \cdots \times_D {A}_D^{(R_0+1)}+\mathcal{E}_t & \text { for } t=T_{R_0}^{*}+1, \ldots, T,
\end{array}\right.
\end{equation}
where $\mathcal{E}_t \in \mathbb{R}^{p_1 \times \cdots \times p_D}$ is the idiosyncratic error that may have serial and cross-sectional dependence as well as heteroskedasticity. $\mathcal{F}_t \in\mathbb{R}^{r_1 \times \cdots \times r_D}$ denotes the random low-dimensional ($r_d \ll p_d$) latent tensor factor. The set of changepoints splits the data into ${R_0}+1$ segments with the $i$-th segment containing the data points $\mathcal{X}_{T_{i-1}^{*}:T_i^{*}}$ ($T_0^{*}=0$, $T_{{R_0}+1}^{*}=T$). For each segment $i \in [R_0+1]$, $A_d^{(i)} \in \mathbb{R}^{p_d \times r_d}$ represents the unknown and deterministic mode-$d$ loading matrix, where $d \in[D]$. The Kronecker products of the loading matrices differ across segments, i.e., $\otimes_{d=D}^1 A_d^{(1)} \neq \otimes_{d=D}^1 A_d^{(2)}\neq \cdots \neq \otimes_{d=D}^1 A_d^{(R_0+1)}$, indicating structural changes in factor loadings. Notably, the dimensions of $\mathcal{F}_t$ are specified to coincide with those of the pseudo-factors (defined later), rather than those of the original latent factors. This specification aligns with the vector factor model literature (e.g., \cite{duan2023quasi,bai2024likelihood}). The construction of $\mathcal{F}_t$ and its relationship to the original latent factors will be illustrated in the example below.

In line with the literature on the vector factor model, a factor model with a break in the factor loadings is equivalent to a model with constant loadings and possibly more pseudo-factors (see, e.g., \cite{han2015tests,bai2016structural,duan2023quasi}). Specifically, there exist matrices $A_d \in \mathbb{R}^{p_d \times r_d}$ with full column rank such that 
\begin{equation}
A_d^{(i)}=A_dB_d^{(i)}, \ \text{for }	i \in [R_0+1], \ d \in [D],
\label{orginal_to_pseudo}
\end{equation}
where $B_d^{(i)} \in \mathbb{R}^{r_d \times r_d}$ are matrices with $\mathrm{rank}(B_d^{(i)}) = r_d^{(i)} \leq r_d$. Here, $r_d^{(i)}$ denotes the mode-$d$ dimension of the original latent factors within the $i$-th segment.
Accordingly, for each $i\in [R_0+1]$, $t \in \{T_{i-1}^{*}+1,\ldots, T_{i}^{*}\}$, model (\ref{model_def}) can be rewritten as: 
\begin{equation}
\begin{aligned}
\mathcal{X}_{t} &= \mathcal{F}_t \times_1 A_1^{(i)} \times_2 \cdots \times_D A_D^{(i)} + \mathcal{E}_t = \mathcal{F}_t \times_1 (A_1 B_1^{(i)}) \times_2 \cdots \times_D (A_D B_D^{(i)}) + \mathcal{E}_t \\
&= (\mathcal{F}_t \times_1 B_1^{(i)} \times_2 \cdots \times_D B_D^{(i)})\times_1 A_1 \times_2 \cdots \times_D A_D + \mathcal{E}_t \\
&\triangleq \mathcal{G}_t\times_1 {A}_1 \times_2 \cdots \times_D {A}_D+\mathcal{E}_t,
\label{pseudo_def}
\end{aligned} 
\end{equation}
where $\mathcal{G}_t=\mathcal{F}_t\times_1 {B}_1^{(i)} \times_2 \cdots \times_D {B}_D^{(i)} \in \mathbb{R}^{r_1 \times \cdots \times r_D}$ denotes the pseudo-factor. 
  
Model (\ref{pseudo_def}) reformulates the time-varying loadings in model (\ref{model_def}) as time-invariant loading matrices, with structural changes reflected in the covariance structure of the pseudo-factors. Specifically, we assume that the vectorized factors $vec(\mathcal{F}_t)$ satisfy 
$$Cov( vec(\mathcal{F}_t)) = \otimes_{d=D}^1 \Sigma_d,$$ where each $\Sigma_d \in \mathbb{R}^{r_d \times r_d}$ for $d \in [D]$ is a positive definite matrix with distinct eigenvalues (see Assumption 1 in Section \ref{sec: theory}). Thus, the covariance matrix of the vectorized pseudo-factors becomes $$
Cov({vec}(\mathcal{G}_t))=\otimes_{d=D}^1 \left(B_d^{(i)} \Sigma_{d} B_d^{(i)\top}\right), \text{ for } i\in [R_0+1], \ t\in \{T_{i-1}^{*}+1,\ldots,T_i^{*}\},
$$
implying that $\mathcal{G}_t$ captures the segment-specific variations. If any matrices $\{B_d^{(i)}\}_{d=1}^D$ are not of full rank, the covariance matrix of $vec(\mathcal{G}_t)$ still preserves the Kronecker product structure but is confined to a lower-dimensional subspace. Specifically, each $B_d^{(i)}$ can be decomposed using singular value decomposition (SVD) as $B_d^{(i)} = \tilde{U}_d^{(i)} \tilde{\Lambda}_d^{(i)} \tilde{V}_d^{(i)\top}$ where $\tilde{\Lambda}_d^{(i)}$ is a diagonal matrix whose diagonal entries are the non-zero singular values of $B_d^{(i)}$. Hence, for $i\in [R_0+1]$ and $t\in \{T_{i-1}^{*}+1,\ldots,T_i^{*}\}$, the covariance structure of $vec(\mathcal{G}_t)$ is then expressed as 
\begin{equation}
	Cov({vec}(\mathcal{G}_t))=\otimes_{d=D}^1 \left(\tilde{U}_d^{(i)} \tilde{\Lambda}_d^{(i)} \tilde{V}_d^{(i)\top} \Sigma_{d} \tilde{V}_d^{(i)} \tilde{\Lambda}_d^{(i)} \tilde{U}_d^{(i)\top}\right)\stackrel{\triangle}{=}\otimes_{d=D}^1 U_d^{(i)}, 
\label{cov_gt}
\end{equation}
which retains the Kronecker product form. In what follows, we utilize the notation $\otimes_{d=D}^1 U_d^{(i)}$ to represent the covariance structure of $vec(\mathcal{G}_t)$ within the $i$-th segment.

Moreover, the representation in (\ref{pseudo_def}) allows for structural breaks in both the factor loadings and the number of latent factors. Let us consider the following example.

\noindent \textbf{Example:} For notational simplicity, this example focuses on 3rd-order tensor observations ($D=3$) with a single change point ($R_0=1$). Let $\dot{\mathcal{F}}_t$ denote the original latent factors, with dimension ${r_1^{(1)}\times r_2^{(1)} \times r_3^{(1)}}$ for $t \in \{1, \ldots, T_1^{*}\}$ and ${r_1^{(2)}\times r_2^{(2)} \times r_3^{(2)}}$ for $t \in \{T_1^{*}+1, \ldots, T\}$. The matrices $\dot{A}_d^{(1)}$ and $\dot{A}_d^{(2)}$ denote the corresponding pre- and post-break mode-$d$ loadings, respectively. Then, model~(\ref{model_def}) with the original latent factors can be rewritten as: 
\begin{equation}
\label{demo_model}
    \mathcal{X}_{t} =\left\{\begin{array}{ll}
\dot{\mathcal{F}}_t\times_1 \dot{A}_1^{(1)} \times_2 \dot{A}_2^{(1)} \times_3 \dot{A}_3^{(1)} +\mathcal{E}_t & \text { for } t=1, \ldots, T_1^{*}\\
\dot{\mathcal{F}}_t\times_1 \dot{A}_1^{(2)} \times_2 \dot{A}_2^{(2)} \times_3 \dot{A}_3^{(2)} +\mathcal{E}_t & \text { for } t=T_1^{*}+1, \ldots, T. \\
\end{array}\right.
\end{equation}
We consider a setting in which each mode exhibits a distinct type of structural break:
\begin{itemize}[leftmargin=10pt]
\item \textbf{Type 1: Augmentation change (mode-1).} The loading spaces before and after the break are not nested:  
$$
 \mathcal{M}(\dot{A}_1^{(1)}) \nsubseteq \mathcal{M}(\dot{A}_1^{(2)}),\
\mathcal{M}(\dot{A}_1^{(2)}) \nsubseteq \mathcal{M}(\dot{A}_1^{(1)}),
$$ 
where $\mathcal{M}(A)$ denotes the linear space spanned by the columns of matrix $A$. In this setting, the dimension of original factors is strictly less than that of the pseudo-factors in both regimes (i.e., $r_1^{(1)} < r_1$ and $r_1^{(2)} < r_1$), reflecting an expansion of the loading space across the break. Without loss of generality, suppose that the columns of $\dot{A}_1^{(1)}$ and $\dot{A}_1^{(2)}$ are linearly independent across regimes; then $r_1 = r_1^{(1)} + r_1^{(2)}$.
\item \textbf{Type 2: Emergence/disappearance change (mode-2).} The loading spaces exhibit a strict inclusion relationship across regimes:
$$
\mathcal{M}(\dot{A}_2^{(1)}) \subsetneq \mathcal{M}(\dot{A}_2^{(2)}) \text{ or } \mathcal{M}(\dot{A}_2^{(1)}) \supsetneq \mathcal{M}(\dot{A}_2^{(2)}).
$$
Thus, factors are allowed to emerge or vanish across segments (i.e., $r_2^{(1)} <r_2^{(2)}=r_2$ or $r_2^{(2)} <r_2^{(1)}=r_2$). For illustration, suppose that $r_2^{(2)} < r_2^{(1)}$ and that $\dot{A}_2^{(2)}$ consists of the first $r_2^{(2)}$ columns of $\dot{A}_2^{(1)}$; then the remaining $r_2^{(1)} - r_2^{(2)}$ factors disappear after the break. 
\item \textbf{Type 3: Rotation change (mode-3).} The loading spaces remain invariant: 
$$
\mathcal{M}(\dot{A}_3^{(1)}) = \mathcal{M}(\dot{A}_3^{(2)}).
$$ 
In this case, although the loading matrices are not identical ($\dot{A}_3^{(1)}\neq \dot{A}_3^{(2)}$), the dimension of the latent factors remains unchanged (i.e., $r_3^{(1)} = r_3^{(2)}=r_3$) and the loadings undergo a rotational transformation, such that $\dot{A}_3^{(2)} = \dot{A}_3^{(1)} \dot{B}_3^{(2)}$ for some nonsingular matrix $\dot{B}_3^{(2)}$. \end{itemize}
\noindent For notational convenience, for $i\in [2]$, let 
\begin{align*}
	\mathbb{X}_{T_1^*}^{(i)} =& [vec(\mathcal{X}_{T_{i-1}^*+1}), \ldots, vec(\mathcal{X}_{T_i^*})]^\top, \quad 
	{\mathbb{F}}_{T_1^*}^{(i)} = [vec({\mathcal{F}}_{T_{i-1}^*+1}), \ldots, vec({\mathcal{F}}_{T_i^*})]^\top,\\
	\mathbb{E}_{T_1^*}^{(i)} =& [vec(\mathcal{E}_{T_{i-1}^*+1}), \ldots, vec(\mathcal{E}_{T_i^*})]^\top, \quad \
	\dot{\mathbb{F}}_{T_1^*}^{(i)} = [vec(\dot{\mathcal{F}}_{T_{i-1}^*+1}), \ldots, vec(\dot{\mathcal{F}}_{T_i^*})]^\top.	
\end{align*}

Then, model (\ref{demo_model}) can be rewritten as follows:
\begin{align}
\left[
\begin{array}{c}
\mathbb{X}_{T_1^*}^{(1)} \\
\mathbb{X}_{T_1^*}^{(2)}
\end{array}
\right]
&=
\left[
\begin{array}{cc}
\dot{\mathbb{F}}_{T_1^*}^{(1)} & \bf{0} \\
\bf{0} & \dot{\mathbb{F}}_{T_1^*}^{(2)}
\end{array}
\right]
\left[
\begin{array}{c}
\left( \dot{A}_3^{(1)} \otimes \dot{A}_2^{(1)} \otimes \dot{A}_1^{(1)} \right)^\top \\
\left( \dot{A}_3^{(2)} \otimes \dot{A}_2^{(2)} \otimes \dot{A}_1^{(2)} \right)^\top
\end{array}
\right] + \left[\begin{array}{c}
\mathbb{E}_{T_1^*}^{(1)} \\
\mathbb{E}_{T_1^*}^{(2)}
\end{array}\right] \notag  \\[0.5em]
&=
\left[
\begin{array}{c}
[ \dot{\mathbb{F}}_{T_1^*}^{(1)} \mid * ] \left( I_{r_3} \otimes I_{r_2} \otimes B_1^{(1)} \right)^{\top} \\[0.5em]
[ * \mid \dot{\mathbb{F}}_{T_1^*}^{(2)}\mid * ] \left( B_{3}^{(2)} \otimes B_{2}^{(2)} \otimes B_1^{(2)} \right)^{\top}
\end{array}
\right]
\left( \dot{A}_3^{(1)} \otimes \dot{A}_2^{(1)} \otimes \left[ \dot{A}_1^{(1)}, \dot{A}_1^{(2)} \right] \right)^\top+ \left[\begin{array}{c}
\mathbb{E}_{T_1^*}^{(1)} \\
\mathbb{E}_{T_1^*}^{(2)}
\end{array}\right] \notag \\[0.5em]
&=
\underbrace{\left[
\begin{array}{c}
\mathbb{F}_{T_1^*}^{(1)} \left( I_{r_3} \otimes I_{r_2} \otimes B_1^{(1)} \right)^{\top} \\[0.5em]
\mathbb{F}_{T_1^*}^{(2)} \left( B_{3}^{(2)} \otimes B_{2}^{(2)} \otimes B_1^{(2)} \right)^{\top}
\end{array}
\right]}_{[vec(\mathcal{G}_1), \ldots, vec(\mathcal{G}_{T})]^\top}
\underbrace{\left( \dot{A}_3^{(1)} \otimes \dot{A}_2^{(1)} \otimes \left[ \dot{A}_1^{(1)}, \dot{A}_1^{(2)} \right] \right)^\top}_{(A_3 \otimes A_2 \otimes A_1)^\top}+ \left[\begin{array}{c}
\mathbb{E}_{T_1^*}^{(1)} \\
\mathbb{E}_{T_1^*}^{(2)}
\end{array}\right]  \\
&=[vec(\mathcal{G}_1), \ldots, vec(\mathcal{G}_{T})]^\top (A_3 \otimes A_2 \otimes A_1)^\top + \left[\begin{array}{c}
\mathbb{E}_{T_1^*}^{(1)} \\
\mathbb{E}_{T_1^*}^{(2)}
\end{array}\right], \notag
\end{align}
where $A_1=[\dot{A}_1^{(1)},\dot{A}_1^{(2)}]$, $A_2=\dot{A}_2^{(1)}$, $A_3=\dot{A}_3^{(1)}$, $B_1^{(1)}=diag(I_{r_1^{(1)}},{\bf{0}}_{r_1^{(2)}\times r_1^{(2)}})$, $B_1^{(2)}=diag({\bf{0}}_{r_1^{(1)}\times r_1^{(1)}}, {I}_{r_1^{(2)}})$, $B_2^{(2)} = diag( I_{r_2^{(2)}}, \; {\bf{0}}_{(r_2^{(1)} - r_2^{(2)}) \times (r_2^{(1)} - r_2^{(2)})})$, and $B_3^{(2)}=\dot{B}_3^{(2)}$. 
Furthermore, $\mathbb{F}_{T_1^*}^{(1)} = [ \dot{\mathbb{F}}_{T_1^*}^{(1)} \; | \; * ]$ and $\mathbb{F}_{T_1^*}^{(2)} = [ * \mid \dot{\mathbb{F}}_{T_1^*}^{(2)} \mid  *]$ characterize the relationship between $\mathcal{F}_t$ and the original factors $\dot{\mathcal{F}}_t$. The asterisk denotes unspecified components introduced to ensure that all rows of $\mathbb{F}_{T_1^*}^{(1)}$ and $\mathbb{F}_{T_1^*}^{(2)}$ have the same variance (to satisfy Assumption 1 in Section \ref{sec: theory}). Note that these asterisk entries are ultimately removed through multiplication with zero blocks in the selection matrices. 

This example illustrates that the representation in (\ref{pseudo_def}) can capture three distinct types of structural breaks. Moreover, this framework accommodates both synchronous and asynchronous changes, allowing different modes to undergo distinct structural changes either simultaneously or at different time points. Additional illustrative examples are provided in the supplementary materials (see Examples 1-4 in Section C).

\noindent {\bf{Remark 1.}} The tensor factor model in (\ref{model_def}) suffers from the identification problem. That is, the model with $(\mathcal{F}_t,$  $A_1^{(i)}, \dots, A_D^{(i)})$ is indistinguishable from the model with $( \mathcal{F}_t \times_1 O_1^{-1} \times_2 \cdots $ $\times_D O_D^{-1}, A_1^{(i)} O_1, \dots,$  $A_D^{(i)} O_D )$ for any invertible matrices $ O_d \in \mathbb{R}^{r_d \times r_d}$. However, the lack of uniqueness does not affect the detection of structural breaks, as the pseudo-factors remain invariant under such transformations. An illustrative example is provided in the supplementary materials (see Example 5 in Section C). To facilitate our estimation, we further assume $p_d^{-1} A_d^{\top} A_d$ asymptotically approximates ${I}_{r_d}$ (see Assumption 3 in Section \ref{sec: theory}), which confines the invertible transformation matrix to the orthogonal one and thereby simplifies the estimation of the loading matrices.

\subsection{Change Point Localization}
\label{CPD_alg}
Since the time-varying loadings can be equivalently reformulated as changes in the covariance structure of the pseudo-factors, we estimate the changepoints by optimizing a penalized quasi-likelihood function defined on the pseudo-factors. We utilize the twice negative quasi-log likelihood as the cost function. For the $i$-th segment, we assume that the pseudo-factors $\mathcal{G}_t$ satisfy
$$\mathbb{E}(\mathcal{G}_t)=\mathcal{M}^{(i)}, \ Cov({vec}(\mathcal{G}_t))=\otimes_{d=D}^1 U_d^{(i)}, \text{ for } t = T_{i-1}^*+1,\ldots, T_i^*,$$
where $\mathcal{M}^{(i)} \in \mathbb{R}^{r_1 \times \cdots \times r_D}$ denotes the segment-specific mean tensor and $\{U_d^{(i)}\}_{d=1}^D$ are the mode-wise covariance matrices defined in (\ref{cov_gt}).
The cost function for the $i$-th segment, denoted by $C(\cdot)$, is then given by:
\small \begin{align}
	&C\left(\mathcal{M}^{(i)},\otimes_{d=D}^1 U_d^{(i)};{\mathcal{G}}_{T_{i-1}^*:T_{i}^*}\right) \nonumber \\
	=&\sum_{t=T_{i-1}^*+1}^{T_i^*} \log(|\otimes_{d=D}^1 U_d^{(i)}|) + \sum_{t=T_{i-1}^*+1}^{T_i^*}vec(\mathcal{G}_{t}-\mathcal{M}^{(i)})^\top(\otimes_{d=D}^{1} {U}_{d}^{(i)})^{-1}vec(\mathcal{G}_{t}-\mathcal{M}^{(i)}) \nonumber \\
	=& \left(T_{i}^*-T_{i-1}^*\right)\left\{ \sum_{d=1}^{D}\left(\prod_{\substack{l=1 \\ l \neq d}}^{D}r_l \right )\log(|{U}_d^{(i)}|)  \right\}  + \sum_{t=T_{i-1}^*+1}^{T_i^*}vec({\mathcal{G}}_{t}-\mathcal{M}^{(i)})^\top(\otimes_{d=D}^{1} {U}_{d}^{(i)})^{-1}vec({\mathcal{G}}_{t}-\mathcal{M}^{(i)}). 
\notag
\end{align}
where $\mathcal{G}_{T_{i-1}^*:T_{i}^*}=\{\mathcal{G}_{T_{i-1}^*+1},\ldots,\mathcal{G}_{T_{i}^*}\}$ denotes the subset of pseudo-factors within the $i$-th segment.
Notably, the pseudo-factors $\mathcal{G}_t$ and the segment-specific parameters $\mathcal{M}^{(i)}$ and $\{U_d^{(i)}\}_{d=1}^D$ are unknown in practice. To evaluate the cost function, we first obtain the estimated pseudo-factors $\widehat{\mathcal{G}}_t$ using the projected mode-wise PCA (PmoPCA) algorithm of \cite{zhang2025tucker}. A detailed description of the algorithm is provided in the supplementary materials (see Algorithm~2 in Section C). The PmoPCA estimator $\widehat{\mathcal{G}}_t$ is asymptotically equivalent to the true pseudo-factor $\mathcal{G}_t$ (see Lemma~A.3). As a result, the covariance structure of $\widehat{\mathcal{G}}_t$ shares the same changepoints as that of the underlying pseudo-factors $\mathcal{G}_t$ asymptotically, thereby facilitating precise detection of structural breaks.

Given the estimated pseudo-factors $\widehat{\mathcal{G}}_t$, the unknown parameters $\mathcal{M}^{(i)}$ and $\{U_d^{(i)}\}_{d=1}^{D}$ are subsequently replaced by their quasi-maximum likelihood estimates (QMLEs). Specifically, differentiating the quasi-log likelihood function with respect to $\mathcal{M}^{(i)}$ and setting the derivative to zero yields the sample mean as the QMLE of the mean tensor: 
$$
\widehat{\mathcal{M}}^{(i)}=\frac{1}{T_i^*-T_{i-1}^*}\sum\nolimits_{t=T_{i-1}^*+1}^{T_i^*}\widehat{\mathcal{G}}_{t}.
$$
In contrast, the QMLEs of covariance matrices in the tensor setting do not admit closed-form solutions, unlike the multivariate normal case where the maximum likelihood estimator (MLE) of the covariance matrix has an explicit analytical expression (\cite{manceur2013maximum}). To address this issue, we adopt an iterative estimation algorithm tailored to the separable tensor covariance structures. Let $\{\widehat{{U}}_d^{(i)}\}_{d=1}^D$ denote the resulting QMLEs of the mode-wise covariance matrices for the estimated pseudo-factors in the $i$-th segment. These matrices are initialized as identity matrices and iteratively updated until convergence, as described in Algorithm \ref{alg1}.

Building on the segment-wise cost function, we define the objective function as a penalized sum of within-segment costs. For a candidate number $R$ and locations of changepoints $\{T_1, \ldots, T_R\}$, the objective function $\mathcal{L}(R, T_{1},\ldots,T_R)$ is defined as
\begin{equation}
\label{obj:cost}
\mathcal{L}(R, T_1,\ldots,T_R)=\sum_{i=1}^{R+1}\left[C\left(\widehat{\mathcal{M}}^{(i)}, \otimes_{d=D}^1 \widehat{U}_d^{(i)}; \widehat{\mathcal{G}}_{T_{i-1}:T_{i}}\right)\right]+ \beta R,
\end{equation}
where the penalty term $\beta R$ is introduced to avoid overfitting, and $\beta$ is chosen as a constant multiple of $\log{\log{(T)}}$ following the log-BIC criterion.

The number and locations of changepoints are then estimated by minimizing the penalized objective function,
\begin{equation}
(\widehat{R}, \widehat{T}_1,\dots,\widehat{T}_{\widehat{R}})=argmin_{R,T_1,\ldots,T_R}\mathcal{L}(R, T_{1},\ldots,T_R),
\label{obj:final}
\end{equation}
where $\widehat{R}$ denotes the estimated number of changepoints and ${\widehat{T}_1,\dots,\widehat{T}_{\widehat{R}}}$ represent the corresponding estimated changepoint locations. 

To minimize the penalized objective function in (\ref{obj:final}), we employ the Pruned Exact Linear Time (PELT) algorithm proposed by \cite{killick2012optimal}. PELT identifies changepoints by recursively minimizing the penalized cost over all possible partitions. At each time point $t$, the algorithm evaluates candidate changepoint locations from a dynamically updated candidate set to compute the optimal segmentation cost and updates the corresponding segmentation accordingly. Compared with classical optimal partitioning approaches, such as the Exact Segment (ES) and Optimal Partitioning (OP) algorithms in \cite{jackson2005algorithm}, PELT incorporates a pruning strategy that discards suboptimal candidates and thereby substantially improves computational efficiency. Implementation details are provided in Algorithm~3 in the supplementary materials.

\begin{algorithm}[ht]
	 \setlength{\baselineskip}{0.85\baselineskip}
	 \renewcommand{\algorithmicrequire}{\textbf{Input:}}
	 \renewcommand{\algorithmicensure}{\textbf{Output:}}
	\caption{Quasi-Maximum Likelihood Estimation Algorithm for Covariance Matrices}
	\label{alg1}
	\begin{algorithmic}[1]
	   \REQUIRE Estimated pseudo-factors $\widehat{\mathcal{G}}_{T_{{i-1}}^*:T_{i}^*}$, estimated factor numbers $\{\widehat{r}_d\}_{d=1}^D$, tolerance $\epsilon >0$, maximum iterations $iter_{\max}$.
	   \ENSURE Estimated covariance matrices $\widehat{U}_d^{(i)} = \widehat{U}_d^{(i)*} / c_d$, $d \in [D-1]$, $\widehat{U}_D^{(i)} = (\prod_{d=1}^{D-1} c_d) \widehat{U}_D^{(i)*}$.
	   \STATE Initialization: $\widehat{U}_d^{(i)*}=\widehat{U}_d^{(i)0}= {I}_{\widehat{r}_d}$, for $d=2,\ldots,D $, and set $m=0$.
	    
	   \STATE $\widehat{U}_1^{(i)*}=\frac{1}{(T_{i}^*-T_{i-1}^*)\widehat{r}_{-1}}\sum_{t=T_{i-1}^*+1}^{T_{i}^*}mat_1\left(\widehat{\mathcal{G}}_t-\widehat{\mathcal{M}}^{(i)}\right)(\otimes_{d=D}^{2}\widehat{U}_d^{(i)*} )^{-1}mat_1\left(\widehat{\mathcal{G}}_t-\widehat{\mathcal{M}}^{(i)}\right)^T$
	   \WHILE{$m < iter_{\max}$}
	   \STATE $\widehat{U}_2^{(i)+}=\frac{1}{(T_{i}^*-T_{i-1}^*)\widehat{r}_{-2}}\sum_{t=T_{i-1}^*+1}^{T_{i}^*}mat_2\left(\widehat{\mathcal{G}}_t-\widehat{\mathcal{M}}^{(i)}\right)(\otimes_{d=D \atop d \neq 2}^{1}\widehat{U}_d^{(i)*})^{-1}mat_2\left(\widehat{\mathcal{G}}_t-\widehat{\mathcal{M}}^{(i)}\right)^T$\\	
	   $\vdots$
       \STATE $\widehat{U}_D^{(i)+}=\frac{1}{(T_{i}^*-T_{i-1}^*)\widehat{r}_{-D}}\sum_{t=T_{i-1}^*+1}^{T_{i}^*}mat_D\left(\widehat{\mathcal{G}}_t-\widehat{\mathcal{M}}^{(i)}\right)(\otimes_{d=D-1}^{1}\widehat{U}_d^{(i)*} )^{-1}mat_D\left(\widehat{\mathcal{G}}_t-\widehat{\mathcal{M}}^{(i)}\right)^T$

       \STATE $\widehat{U}_1^{(i)+}=\frac{1}{(T_{i}^*-T_{i-1}^*)\widehat{r}_{-1}}\sum_{t=T_{i-1}^*+1}^{T_{i}^*}mat_1\left(\widehat{\mathcal{G}}_t-\widehat{\mathcal{M}}^{(i)}\right)(\otimes_{d=D}^{2}\widehat{U}_d^{(i)+})^{-1}mat_1\left(\widehat{\mathcal{G}}_t-\widehat{\mathcal{M}}^{(i)}\right)^T$
       \IF{$\left\|\otimes_{d=D}^{1}\widehat{U}_d^{(i)+} - \otimes_{d=D}^{1}\widehat{U}_d^{(i)*}\right\|_2 < \epsilon $}
	   \STATE break
	   \ENDIF
	   \STATE $m \leftarrow m+1$
	   \STATE $\widehat{U}_d^{(i)*} \leftarrow \widehat{U}_d^{(i)+}$ for $d\in[D]$
       \ENDWHILE
\STATE Calculate $c_d = \operatorname{sgn}(\widehat{{U}}_{11,d}^{(i)*}) \|\widehat{U}_d^{(i)*}\|_F$ for $d \in [D-1]$    	
\end{algorithmic}
\end{algorithm}

\noindent {\bf{Remark 2.}} The projected mode-wise PCA (PmoPCA) integrates data information from all modes through a projection strategy. Unlike the mode-wise PCA (moPCA) of \cite{zhang2025tucker}, which derives estimators by flattening the observed tensor into matrices and relies solely on marginal mode information, PmoPCA enables the loading estimators to capture joint interactions among modes, thereby improving the efficiency of low-rank structure estimation. Similar projection techniques have been widely employed in matrix and tensor factor models (see, e.g., \cite{yu2022projected,han2022rank, han2024tensor}).

\noindent {\bf{Remark 3.}} The number of factors must be estimated before deriving $\widehat{\mathcal{G}}_t$, for which we adopt the eigenvalue-ratio method. Specifically, for each $d \in [D]$, the sample covariance matrix is computed as
\begin{equation}
	\widetilde{M}_d=\frac{1}{T p} \sum_{t=1}^T mat_d(\mathcal{X}_t) mat_d(\mathcal{X}_t)^{\top},
\label{tilde_M_d}
\end{equation}
where $p=\prod_{d=1}^Dp_d$ and $mat_d(\mathcal{X}_t)$ denotes the mode-$d$ matricization of $\mathcal{X}_t$. The estimated number of factors in mode-$d$, denoted by $\widehat{r}_d$, is then determined by
\begin{equation}
	\widehat{r}_d=\underset{1 \leq j \leq r_{\max }}{\arg \max } \frac{{\lambda}_j\left(\widetilde{{M}}_d\right)}{{\lambda}_{j+1}\left(\widetilde{{M}}_d\right)},
\label{factor_num_est}
\end{equation}
where $\lambda_j(\widetilde{M}_d)$ denotes the $j$-th largest eigenvalue of $\widetilde{M}_d$ and $r_{\max}$ is a pre-specified upper bound for the factor number. The consistency of this estimator is provided in Lemma~A.2 of the supplementary materials.

\noindent {{\bf{Remark 4.}}} The consistency of the estimated covariance matrices is established in Lemma A.5 of the supplementary materials. Since the mode-wise covariance matrices $\{U_d^{(i)}\}_{d=1}^{D}$ are identifiable only up to a proportionality constant (i.e., $U_2^{(i)} \otimes U_{1}^{(i)}=cU_2^{(i)}\otimes c^{-1}U_{1}^{(i)}$ for any nonzero constant $c$), we assume that each covariance matrix $U_d^{(i)}$ has a unit Frobenius norm and a positive first diagonal element for $d \in [D-1]$ to ensure uniqueness (see Assumption 2$(i)$ in Section 3). Accordingly, in the final step of Algorithm \ref{alg1}, we perform a normalization procedure on the intermediate estimators $\widehat{U}_d^{(i)*}$. Specifically, we derive the estimated covariance matrices $\widehat{U}_d^{(i)}$ by normalizing $\widehat{U}_d^{(i)*}$ using a scaling factor $c_d= \operatorname{sgn}(\widehat{{U}}_{11,d}^{(i)*})\|\widehat{{U}}_d^{(i)*}\|_F$ for each $d \in [D-1]$, where $\widehat{{U}}_{11,d}^{(i)*}$ denotes the first diagonal element of $\widehat{{U}}_d^{(i)*}$. The estimated mode-$D$ covariance matrix is then rescaled as $\widehat{U}_D^{(i)} = \left(\prod_{d=1}^{D-1} c_d\right) \widehat{U}_D^{(i)*}$.

\section{Theoretical Results}
\label{sec: theory}
\noindent
In this section, we investigate the consistency of the F-TSCPD estimator, focusing on both the estimation of the number and locations of changepoints. To facilitate this analysis, we begin by presenting the following technical assumptions.

\noindent $\mathbf{Assumption  \ 1.}$ Assume that the tensor factors $\mathcal{F}_t \in \mathbb{R}^{r_1 \times \cdots \times r_D}$ are independent with $\mathbb{E}\left(\mathcal{F}_t\right)=0$ and $\mathbb{E}\left\|\mathcal{F}_t\right\|_F^4 \leq c<\infty$ for some constant $c$. The covariance structure of the vectorized factor $vec(\mathcal{F}_t)$ satisfies 
$$Cov( vec(\mathcal{F}_t)) = \otimes_{d=D}^1 \Sigma_d, \ \text{ for } t \in [T],$$ 
where each $\Sigma_d \in \mathbb{R}^{r_d \times r_d}$ for $d\in[D]$ is a positive definite matrix with distinct eigenvalues.

The independence condition guarantees the consistency of the estimated mode-wise covariance matrices, with details illustrated in Lemma A.5 in the supplementary materials. A similar assumption is adopted in \cite{cai2025matrix}, where the consistency of the mode-wise error covariance estimators is established under independence. Moreover, the independence assumption can be viewed as a special case of the framework studied in \cite{bai2024likelihood}. Under Gaussian independence, the sup-LR statistic in \cite{bai2024likelihood} is shown to approximate the sup-Wald and sup-LM statistics proposed in \cite{han2015tests}. We leave extensions to settings with weakly correlated dependence structures for future research.

The Kronecker structure imposed on the covariance of $\mathrm{vec}(\mathcal{F}_t)$ is a technical condition for our likelihood-based method. This structure arises naturally from the matrix and tensor normal distributions \citep{dutilleul1999mle, manceur2013maximum, gupta2018matrix}, providing a substantial reduction in the number of covariance parameters and enhancing computational efficiency. Similar assumptions have been widely used in matrix and tensor data analysis (\cite{zhou2014gemini,he2014graphical,zhu2018multiple,cai2025matrix}).

\noindent $\mathbf{Assumption  \ 2.}$ For each $d \in [D-1]$, $i \in [R_0+1]$, $t\in \{T_{i-1}^*+1,\ldots,T_i^*\}$, let $U_d^{(i)}$ denote the mode-$d$ covariance matrix of the pseudo-factors $\mathcal{G}_t$. 
\begin{enumerate}
	\item [$(i)$] $\|U_d^{(i)}\|_F = 1$ and ${U}_{11,d}^{(i)} >0$, where ${U}_{11,d}^{(i)}$ denotes the first diagonal element of $U_d^{(i)}$. 
	\item [$(ii)$] For all $i \in [R_0+1]$, there exists $\delta>0$ such that $\|\otimes_{d=D}^{1} U_{d}^{(i-1)}-\otimes_{d=D}^{1} U_{d}^{(i)}\| \geq \delta$.
\end{enumerate}

Since the mode-wise covariance matrices $\{U_d^{(i)}\}_{d=1}^{D}$ are identifiable only up to a proportionality constant, for example, $U_2^{(i)} \otimes U_{1}^{(i)}=cU_2^{(i)}\otimes c^{-1}U_{1}^{(i)}$ for any nonzero constant $c$, condition $(i)$ in Assumption 2 ensures the uniqueness of these matrices. Condition $(ii)$ ensures the identifiability of changepoints by preventing the scenario where the loading matrices in consecutive segments differ only by a sign flip, such as $B_d^{(i-1)}=-B_d^{(i)}$. This condition generalizes the changepoint identification condition in the vector factor model literature and it can be viewed as a tensor extension of Assumption 1(2) in \cite{baltagi2017identification} and Assumption 1$(ii)$ in \cite{duan2023quasi}.

\noindent $\mathbf{Assumption  \ 3.}$ Let $A_d \in \mathbb{R}^{p_d \times r_d}$ denote the time-invariant mode-wise loading matrix in model (\ref{pseudo_def}).
For each $d \in[D]$, assume that $\left\|A_d\right\|_{\text {max }} \leq c_d$ for some constant $c_d >0$ and $\left\|p_d^{-1} A_d^{\top} A_d-{I}_{r_d}\right\| \rightarrow 0$ as $\min _d\left\{p_d\right\} \rightarrow \infty$.

\noindent $\mathbf{Assumption \ 4.}$
The vectorized noise process $vec(\mathcal{E}_t)$ is assumed to be $\alpha$-mixing with components $\mathcal{E}_t=\{e_{t, i_1 \cdots i_D}\}$, where $i_d \in [p_d]$, $d \in[D]$, and $t \in[T]$. There exists a positive constant $M$ such that
\begin{enumerate}
	\item [$(i)$] $\mathbb{E}\left(e_{t, i_1 \cdots i_D}\right)=0$ and $\mathbb{E}\left(e_{t, i_1 \cdots i_D}\right)^8 \leq M$;
	\item [$(ii)$] $\sum_{i_1^{\prime}=1}^{p_1} \cdots \sum_{i_D^{\prime}=1}^{p_D}\left|\mathbb{E}\left(e_{t, i_1 \cdots i_D} e_{t, i_1^{\prime} \cdots i_D^{\prime}}\right)\right| \leq M$;
	\item [$(iii)$] $\sum_{s=1}^T \sum_{i_1^{\prime}, j_1^{\prime}=1}^{p_1} \cdots \sum_{i_D^{\prime}, j_D^{\prime}=1}^{p_D}\left|{cov}\left(e_{t, i_1 \cdots i_D} e_{t, j_1 \cdots j_D}, e_{s, i_1^{\prime} \cdots i_D^{\prime}} e_{s, j_1^{\prime} \cdots j_D^{\prime}}\right)\right| \leq M$ for all $j_d \in [p_d]$.
\end{enumerate}

\noindent $\mathbf{Assumption  \ 5.}$
Let $\boldsymbol{\xi}_{i_1 \cdots i_D} = vec\left(T^{-1/2} \sum_{t=1}^T \mathcal{F}_t e_{t, i_1 \cdots i_D}\right)$. There exists a positive constant $c$, such that, for $i_d, j_d \in\left[p_d\right]$, and $d \in[D]$
\begin{enumerate}
	\item [$(i)$] $\mathbb{E}\left\|T^{-1 / 2} \sum_{t=1}^T \mathcal{F}_t^{(d)} \boldsymbol{u}^{\top} \mathcal{E}_t^{(d)} \boldsymbol{v}\right\|^2 \leq c$, for any predifined unit vectors $\boldsymbol{u} \in \mathbb{R}^{p_d}$, $\boldsymbol{v} \in \mathbb{R}^{p_{-d}}$;
	\item [$(ii)$] $\left\|\sum_{i_1^{\prime}=1}^{p_1} \cdots \sum_{i_D^{\prime}=1}^{p_D} \mathbb{E}\left(\boldsymbol{\xi}_{i_1 \cdots i_D} \otimes \boldsymbol{\xi}_{i_1^{\prime} \cdots i_D^{\prime}}\right)\right\|_{\max } \leq c$;
	\item [$(iii)$] $\left\|\sum_{i_1^{\prime}, j_1^{\prime}=1}^{p_1} \cdots \sum_{i_D^{\prime}, j_D^{\prime}=1}^{p_D} \operatorname{cov}\left(\boldsymbol{\xi}_{i_1 \cdots i_D} \otimes \boldsymbol{\xi}_{j_1 \cdots j_D}, \boldsymbol{\xi}_{i_1^{\prime} \cdots i_D^{\prime}} \otimes \boldsymbol{\xi}_{j_1^{\prime} \cdots j_D^{\prime}}\right)\right\|_{\text {max }} \leq c$.
\end{enumerate}

Assumptions 3-5 are consistent with those in \cite{zhang2025tucker}. 
Specifically, due to the inherent non-identifiability of the mode-wise loading matrices in model (\ref{model_def}), Assumption 3 imposes boundedness and asymptotic normalization conditions, thereby effectively restricting the class of admissible transformations to orthogonal matrices. Analogous conditions are adopted in the context of matrix factor models, such as Assumption C of \cite{yu2022projected} and Assumption 2 of \cite{cai2025matrix}. Assumption 4 introduces weak dependence conditions for noise across modes and time. It is essentially an extension of Assumption C in \cite{bai2003inferential} to the tensor setting. Similar conditions have been employed in the matrix factor model literature, including \cite{yu2022projected}, \cite{wang2019factor}, and \cite{chen2023statistical}. Assumption 5 characterizes weak dependence between the factor process and idiosyncratic tensor errors, aligning with Assumption D of \cite{bai2003inferential} for vector factor models and Assumption E of \cite{yu2022projected} for matrix factor models.

\begin{prop}
\label{lemma:second_moment_equiv}
Assume that $T$ and $\left\{p_d\right\}_{d=1}^D$ diverge to infinity, and $\left\{r_d\right\}_{d=1}^D$ are known and remain fixed. Under Assumptions~1-5, the estimated pseudo-factors satisfy
$$
\frac{1}{T}\sum_{t=1}^T
\mathrm{vec}(\widehat{\mathcal G}_t)\mathrm{vec}(\widehat{\mathcal G}_t)^\top
=
\frac{1}{T}\sum_{t=1}^T
(\otimes_{d=D}^1\widehat H_d^{-1})\mathrm{vec}(\mathcal G_t)\mathrm{vec}(\mathcal G_t)^\top (\otimes_{d=D}^1\widehat H_d^{-1})^\top + o_p(1).$$
Here, $\{\widehat{H}_d\}_{d=1}^D$ represent the asymptotic orthogonal transformation matrices, defined as
 $$\widehat{H}_d=\frac{1}{T p p_{-d}} \sum_{t=1}^T mat_d(\mathcal{G}_t) A_{[D]/\{d\}}^{\top} \widetilde{A}_{[D]/\{d\}} \widetilde{A}_{[D] /\{d\}}^{\top} A_{[D] /\{d\}} mat_d(\mathcal{G}_t)^{\top} A_d^{\top} \widehat{A}_d \widehat{\Lambda}_d^{-1},
 $$  
 where $p=\prod_{d=1}^Dp_d$, $p_{-d}=p/p_d$. The matrix $\widetilde{A}_d$ consists of the leading ${r}_d$ eigenvectors of $\widetilde{M}_d$ in (\ref{tilde_M_d}) multiplied by $\sqrt{p_d}$, $\widetilde{A}_{[D]/\{d\}}=\otimes_{\substack{l = D \\ l \neq d}}^{1} \widetilde{A}_l$, and $\widehat{\Lambda}_d$ is the diagonal matrix with diagonal elements being the top $r_d$ eigenvalues of the projected sample covariance matrix $\widehat{M}_d$, given by
 $$
\widehat{M}_d=\frac{1}{T p_d} \sum_{t=1}^T \left(\frac{1}{p_{-d}} mat_d(\mathcal{X}_t) \widetilde{A}_{[D] /\{d\}}\right) \left(\frac{1}{p_{-d}} mat_d(\mathcal{X}_t) \widetilde{A}_{[D] /\{d\}}\right)^{\top} \text{ for } d \in [D].
 $$
\end{prop}

Proposition \ref{lemma:second_moment_equiv} shows the asymptotic equivalence between the sample covariance matrix of the estimated pseudo-factors $\{\widehat{\mathcal{G}}_t\}_{t=1}^T$ and that of the true pseudo-factors $\{{\mathcal{G}}_t\}_{t=1}^T$. This result builds on the consistency result that $\widehat{\mathcal{G}}_t$ is asymptotically close to $\mathcal{G}_t \times_1 \widehat{H}_1^{-1} \times_2 \cdots \times_D \widehat{H}_D^{-1}$ for some rotation matrices $\{\widehat{H}_d\}_{d=1}^D$ (detailed in Lemma A.2). Consequently, the covariance structure of $\widehat{\mathcal{G}}_t$ shares the same changepoints as that of the underlying pseudo-factors $\{\mathcal{G}_t\}_{t=1}^T$ asymptotically, thereby providing theoretical justification for covariance changepoint detection based on $\{\widehat{\mathcal{G}}_t\}_{t=1}^T$. Moreover, we have established the consistency of the estimated factor numbers in Lemma A.2 of the supplementary materials. Although the factor numbers are assumed to be known in this proposition, replacing them with their estimates does not affect the validity of our theoretical results.

\begin{prop}
\label{prop1}
Assume that $\left\{r_d\right\}_{d=1}^D$ are known and remain fixed, and let $r = \prod_{d=1}^D r_d$. Under Assumptions 1-5 and in the absence of changepoints, define the quasi-log likelihood ratio test statistics $\lambda_T^2$ as
$$\lambda_T^2=\max_{\lceil \epsilon T \rceil \leq k \leq \lceil (1-\epsilon)T\rceil }\left\{\log\frac{\mid \sum^T_{t=1}vec(\widehat{\mathcal{G}}_t) vec(\widehat{\mathcal{G}}_t)^{\top}/T\mid^T}{\mid\sum^k_{t=1}vec(\widehat{\mathcal{G}}_t)vec(\widehat{\mathcal{G}}_t)^{\top}/k\mid^k\mid\sum^{T}_{t=k+1}vec(\widehat{\mathcal{G}}_t)vec(\widehat{\mathcal{G}}_t)^{\top}/(T-k)\mid^{T-k}}\right\},$$
where $\{\widehat{\mathcal{G}}_t\}_{t=1}^T$ denote the estimated pseudo-factors, and $\epsilon \in (0,1/2)$ is a small, fixed constant that excludes break dates near the boundaries. Then, for any $\delta \in \mathbb{R}$,
 \begin{equation}
\label{Prop_equ_2}
\lim _{T \rightarrow \infty} P\left\{a_T \lambda_{T}-b_T \leq \delta\right\}=\exp \left\{-2 e^{-\delta}\right\},
\end{equation}
 where $a_T=(2 \log  \log(T))^{1 / 2}$ and $b_T = 2 \log\log(T)+(r / 2) \log \log \log(T)-\log \Gamma(r / 2)$.
\end{prop}

Proposition \ref{prop1} provides an extreme value theory for the quasi-log likelihood ratio test statistics $\lambda_T^2$ under the absence of changepoints. The proof relies on the consistency of the estimated pseudo-factors $\{\widehat{\mathcal{G}}_t\}_{t=1}^T$. Moreover, the result indicates that adding an extra changepoint will result in a decrease in the twice negative quasi-log likelihood of order $O(\log \log(T))$. This observation motivates the choice of the penalty parameter $\beta$ in (\ref{obj:cost}) as $c\log\log(T)$, referred as the log-BIC criterion. Additionally, $\lambda_T$ diverges to infinity when a changepoint is present. To illustrate this, consider the simplest case where a single changepoint located at $T_1$, we have
$$\lambda_T^2 \geq \log\frac{\mid \sum^T_{t=1}vec(\widehat{\mathcal{G}}_t) vec(\widehat{\mathcal{G}}_t)^{\top}/T\mid^T}{\mid\sum^{T_1}_{t=1}vec(\widehat{\mathcal{G}}_t)vec(\widehat{\mathcal{G}}_t)^{\top}/{T_1}\mid^{T_1}\mid\sum^{T}_{t={T_1}+1}vec(\widehat{\mathcal{G}}_t)vec(\widehat{\mathcal{G}}_t)^{\top}/(T-{T_1})\mid^{T-{T_1}}},$$
and under Assumption 2$(ii)$, this yields
$$
{\lambda_T^2}/{T} > \log \left| c \otimes_{d=D}^1 U_d^{(1)} + (1 -c)\otimes_{d=D}^1 U_d^{(2)}\right| - c \log |\otimes_{d=D}^1 U_d^{(1)} | - (1 - c) \log |\otimes_{d=D}^1 U_d^{(1)} | >0.
$$
The argument extends directly to the case of multiple changepoints (see Proposition~3 in the supplementary materials for details).

\begin{thm}
\label{main_thm_1}
Assume that $T_i^* /T \rightarrow \tau_i^{*}$ as $T \rightarrow \infty$ for $i \in [R_0+1]$, where $\tau_1^{*}, \ldots, \tau_{R_0}^{*}$ are fixed constants satisfying $0=\tau_0^{*}<\tau_1^{*}<\cdots<\tau_{R_0}^{*}<\tau_{R_0+1}^{*}=1$. Assume that $\left\{r_d\right\}_{d=1}^D$ are known and remain fixed, and let $r = \prod_{d=1}^D r_d$. Under Assumptions 1-5, set the penalty parameter $\beta=(r+1)(2+\varepsilon) \log\log (T)$ for any $\varepsilon >0$. Then, as $T\rightarrow \infty$, 
$$\mathbb{P}(\widehat{R}=R_0)\rightarrow 1,$$
where $\widehat{R}$ denotes the estimated number of changepoints.
\end{thm}

Theorem 1 establishes the convergence of the estimated number of changepoints. The assumption that each break fraction $T_i^*/T$ converges to a fixed constant is standard in the changepoint literature (see, e.g., \cite{yao1988estimating, tickle2020parallelization}). Theorem 1 can be viewed as an extension of the consistency results in \cite{tickle2020parallelization}. Specifically, we consider changes in the covariance structure of pseudo tensor factors, while the original paper addresses changes in the mean structure of vector time series. Moreover, unlike \cite{tickle2020parallelization}, our proof does not rely on the Gaussian distribution assumption, demonstrating that the proposed result holds under more general conditions.

\begin{cor} 
\label{cor_main_thm_2} 
Under the assumptions of Theorem \ref{main_thm_1}, for any $\alpha >0$, as $T \rightarrow \infty$, 
$$
\mathbb{P}\left(\widehat{R}=R_0;\max _{i=1,\ldots, R_0}\left|\widehat{T}_{i}-T_{i}^*\right| \leq\left\lceil(\log \log (T))^{1+\alpha}\right\rceil\right) \rightarrow 1,
$$
where $\{\widehat{T}_{i}\}_{i=1}^{\widehat{R}}$ denote the estimated locations of changepoints. 
\end{cor}

Corollary 1 establishes the consistency of the estimated changepoint locations and shows that the localization error of the F-TSCPD estimator is bounded by $\left\lceil({\log \log(T)})^{1+\alpha}\right\rceil$, which is a sharper upper bound compared to the traditional bound of $\left\lceil{\log(T)}^{1+\alpha}\right\rceil$ in the existing literature. This improved accuracy, $O(({\log\log(T)})^{1+\alpha})$, arises from the asymptotic distribution of $\lambda_T$, reflecting the enhanced precision of our approach. Extending these results to obtain non-asymptotic bounds, analogous to those in \cite{wang2021optimal} for vector settings, remains an important direction for further research.

\section{Simulation}
\label{sec: sim}
\noindent
In this section, we assess the empirical performance of F-TSCPD by evaluating its accuracy in estimating both the number and locations of changepoints. We compare the performance of our proposed method with the QML estimator from \cite{duan2023quasi}. We also consider two additional benchmark methods. The first flattens each tensor observation into a vector and applies covariance-based changepoint detection, referred to as Multivariate Flattened CPD (MF-CPD), while the second randomly selects a single time series and detects changes in its covariance structure, termed Univariate Extraction CPD (UE-CPD).

\subsection{Simulation settings}
We generate data for three types of structural changes under model (\ref{pseudo_def}), with $D=3$ and factor ranks $(r_1, r_2, r_3) = (2, 3, 4)$. The tensor factor $\mathcal{F}_t \in \mathbb{R}^{r_1 \times r_2 \times r_3}$ is generated using the following autoregressive model 
$$
\mathcal{F}_t=\phi \mathcal{F}_{t-1}+\sqrt{1-\phi^2} \mathcal{V}_t, \quad t \in[T],
$$
where ${vec}\left(\mathcal{V}_t\right) \sim N_r\left({0}, {I}_r\right)$ with $r=r_1r_2r_3$, and $\phi$ controls the temporal dependence of tensor factors. For each $d \in[D]$, the time-invariant loading matrix $A_d$ is taken as $\sqrt{p_d}$ times the first $r_d$ left singular vectors obtained from the singular value decomposition (SVD) of a matrix with standard normal entries. 

The tensor noise $\mathcal{E}_t \in \mathbb{R}^{p_1 \times p_2 \times p_3}$ is generated from the following model
$$
\mathcal{E}_t=\psi \mathcal{E}_{t-1}+\sqrt{1-\psi^2} \mathcal{U}_t, \quad t \in[T],
$$
where $\operatorname{vec}\left(\mathcal{U}_t\right) \sim N\left(0, \boldsymbol{\Delta}_D \otimes \cdots \otimes \boldsymbol{\Delta}_1\right)$, and each covariance matrix $\boldsymbol{\Delta}_d$ is designed with unit diagonal elements and the off-diagonal elements are set to $1 / p_d$. The use of the tensor normal distribution for $\mathcal{U}_t$ ensures that the noise exhibits both intra-mode and inter-mode correlations (\cite{hoff2011separable,fosdick2014separable}). The parameter $\psi$ controls the temporal correlation of tensor noises. We choose $ (\phi, \psi)$ from the set $\{(0,0), (0.4,0), (0,0.8), (0.4,0.8)\}$, resulting in uncorrelated tensor observations, observations with temporally correlated factors, observations with temporally correlated noise, and observations where both factors and noise exhibit temporal correlation, respectively.

The sequence of pseudo-factors $\{\mathcal{G}_t\}_{t=1}^T$ is generated following model (\ref{pseudo_def}). To accommodate different types of structural changes, the matrix $B_d^{(i)}$ for each segment $i\in [R_0+1], d \in [D]$ is constructed as follows:

\noindent{\bf{Case 1: (Singular Matrix)}} $B_d^{(i)}$ is generated as an $r_d \times r_d$ matrix with standard normal entries, with its last row identical to the first row. 

\noindent{\bf{Case 2: (Full Rank Matrix)}} $B_d^{(i)}$ is constructed as a lower triangular matrix, where the diagonal elements start at 0.5 and increase by 0.5 for each subsequent element (e.g., 0.5, 1.5, and 2.5 for a three-dimensional case). All sub-diagonal entries are independently drawn from a standard normal distribution.

\noindent{\bf{Case 3: (Rank Transition Matrix)}} $B_d^{(i)}$ is specified as a lower triangular matrix whose diagonal elements are all equal to 1, except for the last diagonal element, which is set to $m_i=1-\frac{i}{R_0+1}$. As $m_i$ decreases to zero, the matrix changes from full rank to singular. The sub-diagonal entries increase by one with each step away from the diagonal. For example, in the three-dimensional case, the matrix is constructed as $[ 1, 0, 0; 2, 1, 0 ; 3, 2, m_i]$.

The dimensions of tensor observation $(p_1, p_2, p_3)$ are chosen from the set $\{(10,10,10),(20,$ $20,20),(100,100,100),(200,200,200)\}$. To evaluate the performance of our proposed method in estimating the number of changepoints, we focus on Case 1 and examine settings where $(T,R_0) \in \{(200,4),(300$, $5),(400,6),(500,7)\}$. To assess its accuracy in estimating the locations of changepoints, we set the number of changepoints to $R_0=4$ and consider sample size $T \in \{100,200\}$. Additionally, we consider two settings for the pre-specified changepoint locations $\{T_i^*\}_{i=1}^{R_0}$. We first examine a setting in which the changepoint locations are uniformly spaced, defined as
 $$
 T_i^*=\lceil iT/(R_0+1) \rceil, \text{ for } i \in [R_0].
 $$
 As an alternative configuration, we place the changepoints closer to the boundaries and set
 $$T_i^* = \lceil{\frac{iT}{10}\mathbb{I}(i \leq \lceil{\frac{R_0+1}{2}}\rceil) + \frac{(9-R_0+i)T}{10} \mathbb{I}(i > \lceil{\frac{R_0+1}{2}}\rceil) }\rceil, \text{ for } i \in [R_0].
 $$
   Notably, the rank of pseudo-factors in all simulations are estimated using the ratio-based procedure in equation (\ref{factor_num_est}). All the simulation results are based on 1000 independent replications and the averaged results are reported.

\subsection{Estimating the number of changepoints}
This section evaluates the performance of different methods in estimating the number of changepoints. The estimation accuracy is measured by the mean absolute error (MAE) between the estimated and true number of changepoints across replications, defined as 
$$
\text{MAE}=\frac{1}{M}\sum_{m=1}^M|\widehat{R}_m-R_0|,
$$
where $M$ is the total number of replications and $\widehat{R}_m$ denotes the estimated number of changepoints in the $m$-th replication. Table \ref{MAE_case_1_uniform_2} displays the MAE results for $(p_1, p_2, p_3) \in \{(20,20,20),(200,200,200)\}$ under the uniform changepoint setting. Additional results for other dimensions and for the boundary changepoint setting are provided in Tables A.1-A.3 in the supplementary materials.

As shown in these tables, our proposed method demonstrates superior performance in estimating the number of changepoints. These results confirm the theoretical convergence properties established in Theorem \ref{main_thm_1}. While the estimation accuracy slightly decreases as the correlation parameters $(\phi, \psi)$ increase, our method remains considerably more stable and precise than the alternatives. Moreover, as the dimension of tensor observation increases, the performance of our method further improves, reflecting its scalability and robustness in high-dimensional settings.

\begin{table}[htbp]
\renewcommand{\arraystretch}{0.55}
\centering
\resizebox{\textwidth}{!}{%
\begin{tabular}{c c c c  c c c c c c c }
\hline
\hline
 & & & \multicolumn{4}{l}{$(p_1,p_2,p_3)=(20,20,20)$} & \multicolumn{4}{l}{$(p_1,p_2,p_3)=(200,200,200)$} \\ 
\cmidrule(r){4-7}  \cmidrule(r){8-11}  
$(\phi,\psi)$ & $T$ &$R_0$ &  \footnotesize{F-TSCPD} & \footnotesize{QML} & \footnotesize{MF-CPD} & \footnotesize{UE-CPD} &\footnotesize{F-TSCPD} & \footnotesize{QML} & \footnotesize{MF-CPD} & \footnotesize{UE-CPD} \\ \hline
\noalign{\vskip 3pt}
\multirow{4}{*}{(0.0, 0.0)} 
& 200 & 4 & \bf{0.05} & 1.10 & 1.25 & 2.04 & \bf{0.03} & 0.81 & 1.32 & 2.07 \\
& 300 & 5 & \bf{0.23} & 1.03 & 1.36 & 2.93 & \bf{0.17} & 0.95 & 1.21 & 2.41 \\
& 400 & 6 & \bf{0.34} & 1.26 & 1.73 & 2.89 & \bf{0.28} & 1.01 & 1.52 & 2.54 \\
& 500 & 7 & \bf{0.46} & 1.43 & 1.69 & 2.22 & \bf{0.37} & 1.22 & 1.61 & 2.11\\
\cline{1-11}
\noalign{\vskip 3pt}
\multirow{4}{*}{(0.4, 0.0)} 
& 200 & 4 & \bf{0.10} & 0.88 & 2.70 & 2.32 & \bf{0.01} & 1.09 & 2.94 & 2.08 \\
& 300 & 5 & \bf{0.52} & 1.20 & 2.82 & 3.37 & \bf{0.36} & 1.02 & 2.14 & 2.91\\
& 400 & 6 & \bf{0.53} & 1.05 & 3.01 & 3.00 & \bf{0.71} & 1.17 & 2.56 & 2.72 \\
& 500 & 7 & \bf{0.85} & 1.57 & 3.41 & 2.61 & \bf{0.66} & 1.41 & 2.73 & 2.09 \\
\cline{1-11}
\noalign{\vskip 3pt}
\multirow{4}{*}{(0.0, 0.8)} 
& 200 & 4 & \bf{0.27} & 0.93 & 1.48 & 2.06 & \bf{0.19} & 1.16 & 1.27 & 2.72 \\
& 300 & 5 & \bf{0.36} & 1.04 & 1.40 & 2.47 & \bf{0.28} & 1.09 & 1.21 & 2.29\\
& 400 & 6 & \bf{0.53} & 1.10 & 1.63 & 2.76 & \bf{0.74} & 1.25 & 1.46 & 2.55 \\
& 500 & 7 & \bf{1.19} & 1.52 & 2.03 & 2.38 & \bf{0.91} & 1.58 & 1.79 & 2.09\\
\cline{1-11}
\noalign{\vskip 3pt}
\multirow{4}{*}{(0.4, 0.8)} 
& 200 & 4 & \bf{0.53} & 1.02 & 2.24 & 3.75 & \bf{0.14} & 1.03 & 1.92 & 3.21 \\
& 300 & 5 & \bf{0.78} & 1.09 & 3.04 & 3.55 & \bf{0.36} & 1.14 & 2.41 & 3.12 \\
& 400 & 6 & \bf{0.92} & 1.18 & 3.34 & 3.39 & \bf{0.19} & 1.17 & 3.49 & 3.01  \\
& 500 & 7 & \bf{1.36} & 1.57 & 3.81 & 2.20 & \bf{0.82} & 1.41 & 3.75 & 2.09\\
\hline
\hline
\end{tabular}}
\caption{The mean absolute error (MAE) of the estimated number of changepoints under the uniformly distributed changepoint setting with $(p_1,p_2,p_3)\in \{(20,20,20),(200,200,200)\}$.}
\label{MAE_case_1_uniform_2}
\end{table}

\subsection{Estimating the locations of changepoints}
\label{num_sim}
This section presents the results on the accuracy of the estimated changepoint locations. Performance is evaluated using two metrics: the Adjusted Rand Index (ARI) in \cite{guo2022multivariate} and the Average Hausdorff distance in \cite{wang2021statistically} and \cite{londschien2023random}. Details on these metrics are accessible in Section D of the supplementary materials. We primarily report the results using the ARI, while those based on the Average Hausdorff distance are provided in Tables A.10-A.17 in the supplementary materials.

\begin{table}[htbp]
\renewcommand{\arraystretch}{0.55}
\centering
\begin{tabular}{c  c  c c c c c c c }
\hline
\hline
 & \multicolumn{4}{l}{$T=100$} & \multicolumn{4}{l}{$T=200$} \\ 
\cmidrule(r){2-5}  \cmidrule(r){6-9}  
$(\phi,\psi)$ & \footnotesize{F-TSCPD} & \footnotesize{QML} & \footnotesize{MF-CPD} & \footnotesize{UE-CPD} &\footnotesize{F-TSCPD} & \footnotesize{QML} & \footnotesize{MF-CPD} & \footnotesize{UE-CPD} \\ \hline
\noalign{\vskip 3pt}
Case 1 &&&&&&\\
(0.0,0.0) & \bf{1.0000} & 0.9029 & 0.5374 & 0.4332 & \bf{1.0000} & 0.9053 & 0.5105 & 0.5752 \\
(0.4,0.0) & \bf{0.9986} & 0.8612 & 0.5453 & 0.5553 & \bf{0.9988} & 0.9257 & 0.5245 & 0.5539 \\
(0.0,0.8) & \bf{1.0000} & 0.8924 & 0.5484 & 0.454 & \bf{1.0000} & 0.9310 & 0.5839 & 0.5566 \\
(0.4,0.8) & \bf{0.9990} & 0.8985 & 0.562 & 0.5143 & \bf{0.9981} & 0.8992 & 0.5312 & 0.6352 \\
\cline{1-9}
\noalign{\vskip 3pt}
Case 2 &&&&&&\\
(0.0,0.0) & \bf{1.0000} & 0.9406 & 0.6401 & 0.3449 & \bf{1.0000} & 0.9088 & 0.6332 & 0.5688 \\
(0.4,0.0) & \bf{0.9789} & 0.9656 & 0.6396 & 0.4606 & \bf{0.9749} & 0.9035 & 0.6343 & 0.5732 \\
(0.0,0.8) & \bf{1.0000} & 0.9539 & 0.6331 & 0.3507 & \bf{1.0000} & 0.9213 & 0.6294 & 0.5188 \\
(0.4,0.8) & \bf{0.9832} & 0.9357 & 0.6320 & 0.5011 & \bf{0.9678} & 0.8978 & 0.6333 & 0.5888 \\
\cline{1-9}
\noalign{\vskip 3pt}
Case 3 &&&&&&\\
(0.0,0.0) & 0.8641 & \bf{0.8694} & 0.6565 & 0.3968 & \bf{0.9217} & 0.8005 & 0.3937 & 0.4438 \\
(0.4,0.0) & \bf{0.8379} & 0.8258 & 0.6724 & 0.3948 & \bf{0.8674} & 0.8101 & 0.4473 & 0.6292 \\
(0.0,0.8) & \bf{0.8730} & 0.7781 & 0.6678 & 0.4716 & \bf{0.9307} & 0.8010 & 0.3926 & 0.5122 \\
(0.4,0.8) & \bf{0.8085} & 0.7968 & 0.6597 & 0.5200 & \bf{0.9020} & 0.7970 & 0.4429 & 0.5254 \\
\hline
\hline
\end{tabular}
\caption{Adjusted Rank Index $(ARI)$ between estimated and pre-specified changepoint locations under a uniformly distributed changepoint setting for $(p_1,p_2,p_3)=(200,200,200)$.}
\label{ARI_uni_200}
\end{table}

\begin{table}[htbp]
\renewcommand{\arraystretch}{0.55}
\centering
\begin{tabular}{c  c  c c c c c c c }
\hline
\hline
 & \multicolumn{4}{l}{$T=100$} & \multicolumn{4}{l}{$T=200$} \\ 
\cmidrule(r){2-5}  \cmidrule(r){6-9}  
$(\phi,\psi)$ & \footnotesize{F-TSCPD} & \footnotesize{QML} & \footnotesize{MF-CPD} & \footnotesize{UE-CPD} &\footnotesize{F-TSCPD} & \footnotesize{QML} & \footnotesize{MF-CPD} & \footnotesize{UE-CPD} \\ \hline
\noalign{\vskip 3pt}
Case 1 &&&&&&\\
(0.0,0.0) & \bf{0.9983} & 0.8129 & 0.8074 & 0.4399 & \bf{1.0000} & 0.8886 & 0.8142 & 0.6274 \\
(0.4,0.0) & \bf{0.9992} & 0.7940 & 0.8680 & 0.4519 & \bf{0.9921} & 0.8747 & 0.8303 & 0.4293 \\
(0.0,0.8) & \bf{0.9931} & 0.8253 & 0.7933 & 0.5225 & \bf{1.0000} & 0.8968 & 0.8429 & 0.6725 \\
(0.4,0.8) & \bf{0.9970} & 0.7686 & 0.8727 & 0.5038 & \bf{0.9918} & 0.8938 & 0.8804 & 0.4856 \\
\cline{1-9}
\noalign{\vskip 3pt}
Case 2 &&&&&&\\
(0.0,0.0) & \bf{1.0000} & 0.7956 & 0.6322 & 0.4742 & \bf{1.0000} & 0.8053 & 0.6711 & 0.6326 \\
(0.4,0.0) & \bf{0.9635} & 0.8121 & 0.6333 & 0.4276 & \bf{0.9503} & 0.8125 & 0.4524 & 0.4207 \\
(0.0,0.8) & \bf{0.9992} & 0.8036 & 0.6283 & 0.4310 & \bf{1.0000} & 0.8037 & 0.6712 & 0.5106 \\
(0.4,0.8) & \bf{0.9042} & 0.8133 & 0.6185 & 0.3880 & \bf{0.9300} & 0.8005 & 0.4563 & 0.4540 \\
\cline{1-9}
\noalign{\vskip 3pt}
Case 3 &&&&&&\\
(0.0,0.0) & \bf{0.9423} & 0.8101 & 0.5655 & 0.3550 & \bf{0.9781} & 0.8841 & 0.5071 & 0.5545 \\
(0.4,0.0) & \bf{0.8795} & 0.7702 & 0.4163 & 0.4217 & \bf{0.9607} & 0.8877 & 0.5886 & 0.4296 \\
(0.0,0.8) & \bf{0.9536} & 0.8106 & 0.6147 & 0.4423 & \bf{0.9778} & 0.8900 & 0.5094 & 0.5352 \\
(0.4,0.8) & \bf{0.9168} & 0.8112 & 0.4595 & 0.3808 & \bf{0.9393} & 0.8880 & 0.5784 & 0.5277 \\
\hline
\hline
\end{tabular}
\caption{Adjusted Rank Index $(ARI)$ between estimated and pre-specified changepoint locations under boundary distributed changepoint setting for $(p_1,p_2,p_3)=(200,200,200)$.}
\label{ARI_boundary_200}
\end{table}

Tables \ref{ARI_uni_200} and \ref{ARI_boundary_200} present the ARI values under uniformly and boundary-distributed changepoint settings for $(p_1,p_2,p_3)=(200,200,200)$, respectively. Additional results for $(p_1,p_2,p_3) \in \{(10,10,10),(20,20,20),(100,100,100)\}$ are provided in Tables A.4-A.9 in Section D of the supplementary materials. As shown in these tables, the proposed method almost attains the highest estimation accuracy across all types of changes, regardless of whether the changepoints are uniformly or boundary distributed. Its performance further improves as the sample size $T$ increases, indicating enhanced stability with more observations. Although larger correlation parameters $(\phi,\psi)$ lead to a slight decrease in accuracy for all methods, particularly in Cases 2-3, our proposed method continues to outperform the alternatives, underscoring its robustness in scenarios with temporal dependencies.

\section{Real Data Analysis}
\label{sec: real data}
In this section, we apply the proposed method to three datasets: the Fama-French 25 portfolio Dataset, the Worldwide Trading Data, and the New York City Trip Record Data. We implement the proposed F-TSCPD method and compare its performance with three alternative approaches as in Section \ref{sec: sim}. Since the actual changepoints in real-world data are unknown, the evaluation is conducted based on external reference periods, including
\begin{itemize}
\item \textbf{The National Bureau of Economic Research (NBER) recessions}\\ 
The National Bureau of Economic Research (NBER) recessions, accessible at \url{https://www.nber.org/research/business-cycle-dating}, are officially recognized business cycles determined by the NBER. They represent periods of significant and sustained declines in overall economic activity, identified using a combination of indicators such as GDP, employment rates, and income levels. As these recessions usually coincide with sharp changes in market returns and volatility, we employ them as candidates for real structural breaks in economic and financial time series for performance evaluation. Figure A.1 of the supplementary materials shows eight recessions since 1963, with the most recent recession occurring from February to April 2020 during the COVID-19 pandemic.
\item \textbf{The Interest Rate Inversion Events}\\ The interest rate inversion events, available at \url{https://en.wikipedia.org/wiki/Yield_curve}, refer to periods when long-term government bond yields fall below short-term yields, often serving as a leading indicator of economic recessions. As illustrated in Figure A.2 of the supplementary materials, each inversion event coincides with a period of economic crisis. Accordingly, these intervals are employed as external reference changepoints to evaluate the performance of the detection methods.
\end{itemize}
To assess the performance of different methods, we compare the detected changepoints with these external reference periods using recall and precision metrics. We define an estimated changepoint as a correct detection if it falls within a reference period, and a false detection otherwise. Correspondingly, a reference period is correctly detected if at least one estimated changepoint falls within that period. Recall measures the proportion of reference events that are correctly identified, while precision represents the proportion of total estimated changepoints that are correct detections. For each dataset, we separately use NBER recessions and the interest rate inversion events as external reference periods. This section highlights the results using the NBER recessions, while additional results are provided in Section E of the supplementary materials.

Furthermore, for the New York City Trip Record Data, we also use Manhattan's extreme weather records (e.g., hurricanes and heavy rainfall) (available at \url{https://www.weather.gov/wrh/climate}) as additional external reference periods. For each event, the week before and the week after its date is treated as a changepoint interval (see Figure~A.3 in the supplementary materials).

\subsection{Fama-French 25 portfolio dataset}
\label{FF25_section}
In this section, we apply our proposed method to the widely used Fama-French 25 portfolio dataset (available at \url{http://mba.tuck.dartmouth.edu/pages/faculty/ken.french/Data_Library/tw_5_ports.html}), which has been extensively employed in factor model applications (e.g., \cite{wang2019factor,chen2021open,liu2019helping,yu2022projected,lettau2022high,zhou2022tensor,he2024online}). This dataset consists of monthly, market-adjusted return series, structured as a 5 $\times$ 5 matrix. Each entry in the matrix observes a portfolio formed by the intersection of 5 groups based on firm size (market equity, ME) and 5 groups based on the book-to-market ratio (BE/ME). Our analysis is conducted over a 662-month time span from March 1966 to April 2021. Following the preprocessing procedures outlined in the previous studies (\cite{wang2019factor, yu2019robust, he2024online}), which involves removing monthly market excess returns and standardizing each time series individually, the resulting matrix time series is denoted as $X_t \in \mathbb{R}^{5\times5}$, $t\in [662]$. Furthermore, we transform the data by taking log return to address its temporal dependencies. 

\begin{figure}[H]
    \centering
    \includegraphics[width=1.2\textwidth]{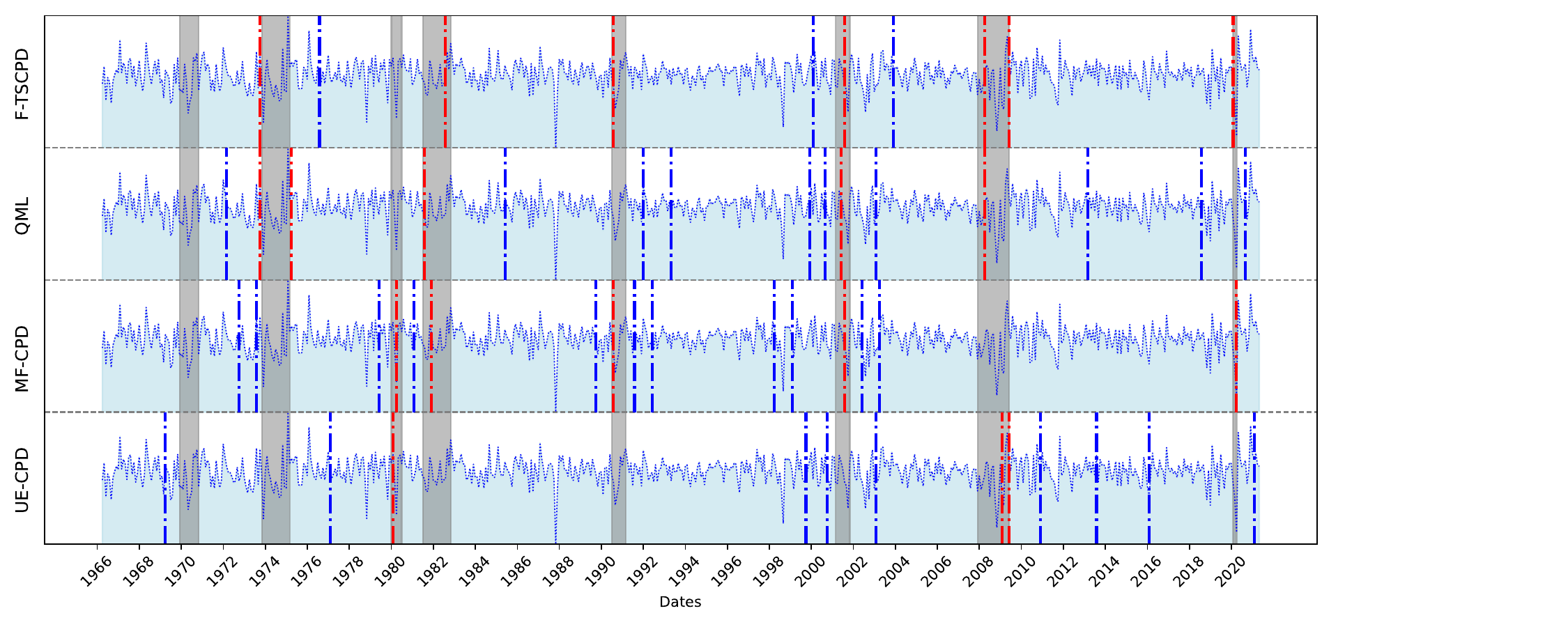}
    \caption{The changepoint detection results for the Fama-French 25 portfolio dataset. The blue and red dashed lines mark false and correct detections, respectively. The four sections, from top to bottom, correspond to four methods, labeled on the left. The dotted curve shows the average portfolio return, with shaded grey areas indicating NBER recession dates.}
    \label{FF25_result}
\end{figure}

Before detecting the changepoints, we first estimate the number of pseudo-factors. The eigenvalue-ratio method in equation (\ref{factor_num_est}) suggests that $(\widehat{r}_1,\widehat{r}_2)=(1,1)$, as shown by the scree plot in Figure~A.4 in the supplementary materials. For better illustration, we set the factor numbers to $(\widehat{r}_1,\widehat{r}_2)=(3,3)$. Figure \ref{FF25_result} displays the changepoints detected by four different methods. Our model successfully identifies six out of eight NBER recession periods, whereas alternative methods only detected 2-5 NBER recession dates and exhibited a higher rate of false detections. As demonstrated in Table \ref{Recall_precision_comparison}, our method consistently achieves the highest precision and recall. Additionally, when applied to a randomly selected series, the univariate changepoint analysis identifies only two recession periods. The analysis in Figure A.5 in the supplementary materials reveals no consistent changepoints across the examined 25 portfolios. Furthermore, the aggregation of changepoints from individual univariate analyses yields the identification of only five recession periods while producing an elevated rate of false detections.

\subsection{Worldwide Trading Data}
This section analyzes Worldwide Trading Data (\url{https://oec.world/en/home-a}), which records annual import and export volumes across diverse product categories, multiple countries, and temporal intervals. Our analysis spans the years 1963 to 2017. We exclude countries with minimal trading volumes (first quantile) to focus on significant trade flows, refining the dataset to 43 products and 59 countries. The lists of countries and products included are provided in the Table A.19 and A.20 in the supplementary materials. To address dependencies within the data, we apply a log return transformation to each time series, resulting in 3rd-order tensor time series denoted by $\mathcal{X}_t \in \mathbb{R}^{43 \times 59 \times 59}$, $t \in [55]$. The three modes represent product categories, export countries and import countries, respectively.

To determine the number of pseudo-factors, we apply the eigenvalue-ratio criterion as in Section~\ref{FF25_section}. As illustrated by the scree plots in Figure~A.8 of the supplementary materials, the estimated factor dimensions $(\widehat{r}_1, \widehat{r}_2, \widehat{r}_3) = (2, 1, 1)$ appear inadequate for subsequent analysis. Therefore, following \cite{zhang2025tucker, chen2021factor}, we set the factor dimensions to $(\widehat{r}_1, \widehat{r}_2, \widehat{r}_3) = (6, 4, 4)$.

\begin{figure}[ht]
    \centering
    \includegraphics[width=1.2\textwidth]{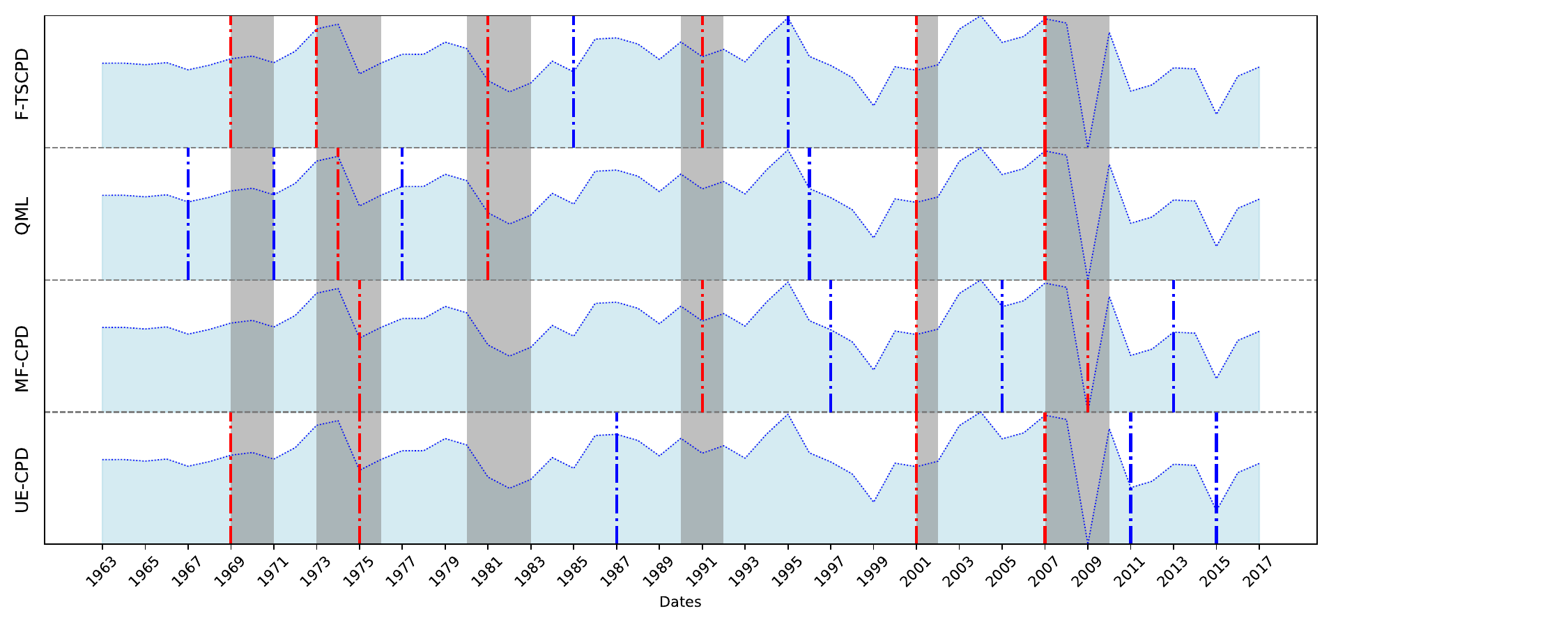}
    \caption{The changepoint detection results for the Worldwide Trading Data. The blue and red dashed lines mark false and correct detections, respectively. The four sections, from top to bottom, correspond to four methods, labeled on the left. The dotted curve shows the average trading volume after data preprocessing, with shaded gray areas indicating NBER recession dates.}
    \label{WTD_result}
\end{figure}

Figure \ref{WTD_result} illustrates the detected changepoints. Due to the annual frequency of observations, adjacent NBER recession periods in 1980 and 1981 are aggregated into a single episode. Our method successfully identifies six of the seven recession periods, outperforming the alternative approaches which detect at most four recession periods. Our method demonstrates evident quantitative advantage in the precision and recall metrics shown in Table \ref{Recall_precision_comparison}, highlighting its effectiveness. As shown in Figure A.9 in the supplementary materials, no consistent changepoints emerge across all sequences when examining the results from univariate sequences. Combining changepoints from individual univariate analyses identifies only six recession periods, with a noticeable increase in false detections.

\begin{table}[H]
\renewcommand{\arraystretch}{0.7}
\centering
\begin{tabular}{c cc c c c c}
\hline
\hline
\multirow{2}{*}{Method} & \multicolumn{2}{l}{Fama French 25 portofios} & \multicolumn{2}{l}{Worldwide Trading Data}&\multicolumn{2}{l}{Taxi Traffic Data} \\ \cmidrule(r){2-3} \cmidrule(r){4-5}  \cmidrule(r){6-7}  
& Recall & Precision & Recall & Precision & Recall & Precision \\ \hline
{F-TSCPD}&\bf{75.0}\% &\bf{70.0}\% &\bf{85.7}\% &\bf{75.0}\% &\bf{41.2}\% &\bf{47.1}\% \\
 \cline{1-7}
{QML}&50.0\% &33.3\% &57.1\% &50.0\% &\bf{41.2}\% &44.4\% \\
\cline{1-7}
{MF-CPD}&62.5\% &31.3\% &57.1\% &57.1\% &35.3\% &38.9\% \\
 \cline{1-7}
 {UE-CPD}&25.0\% &25.0\% &57.1\% &57.1\% &\bf{41.2}\% &43.8\% \\
\hline
\hline
\end{tabular}
\caption{Comparison of recall and precision among four methods across three datasets, evaluated based on NBER recessions.}
\label{Recall_precision_comparison}
\end{table}

\subsection{Taxi traffic in New York city}
In this example, we analyze the trip records from Yellow Taxi rides in New York City, accessible at \url{https://www1.nyc.gov/site/tlc/about/tlc-trip-record-data.page}. We focus specifically on rides occurring within Manhattan Island from January 1, 2016, to December 31, 2023, comprising approximately 47 million records. As in \cite{chen2021factor}, the geographic framework shall consist of 69 predefined zones within Manhattan, while the temporal dimension is discretized into 24 consecutive hourly intervals per day, commencing at 0:00 am. The total number of rides moving among the zones starting at each hour is counted, yielding a $\mathcal{X}_t \in \mathbb{R}^{69\times69\times24}$ tensor for each day. For instance, $x_{t,i_1,i_2,i_3}$ is the number of trips from zone $i_1$ (the pick-up zone) to zone $i_2$ (the drop-off zone) with the pickup time in the $i_3$-th hourly period on day $t$. 

The eigenvalue-ratio method indicates $(\widehat{r}_1, \widehat{r}_2, \widehat{r}_3) = (1, 1, 1)$, as shown in Figure~A.12 in the supplementary materials. However, this specification is inappropriate for further analysis. Following \cite{chen2021factor}, we set the factor dimensions to $(\widehat{r}_1, \widehat{r}_2, \widehat{r}_3) = (4, 4, 4)$.

\begin{figure}[htbp]
    \centering
    \includegraphics[width=1.2\textwidth]{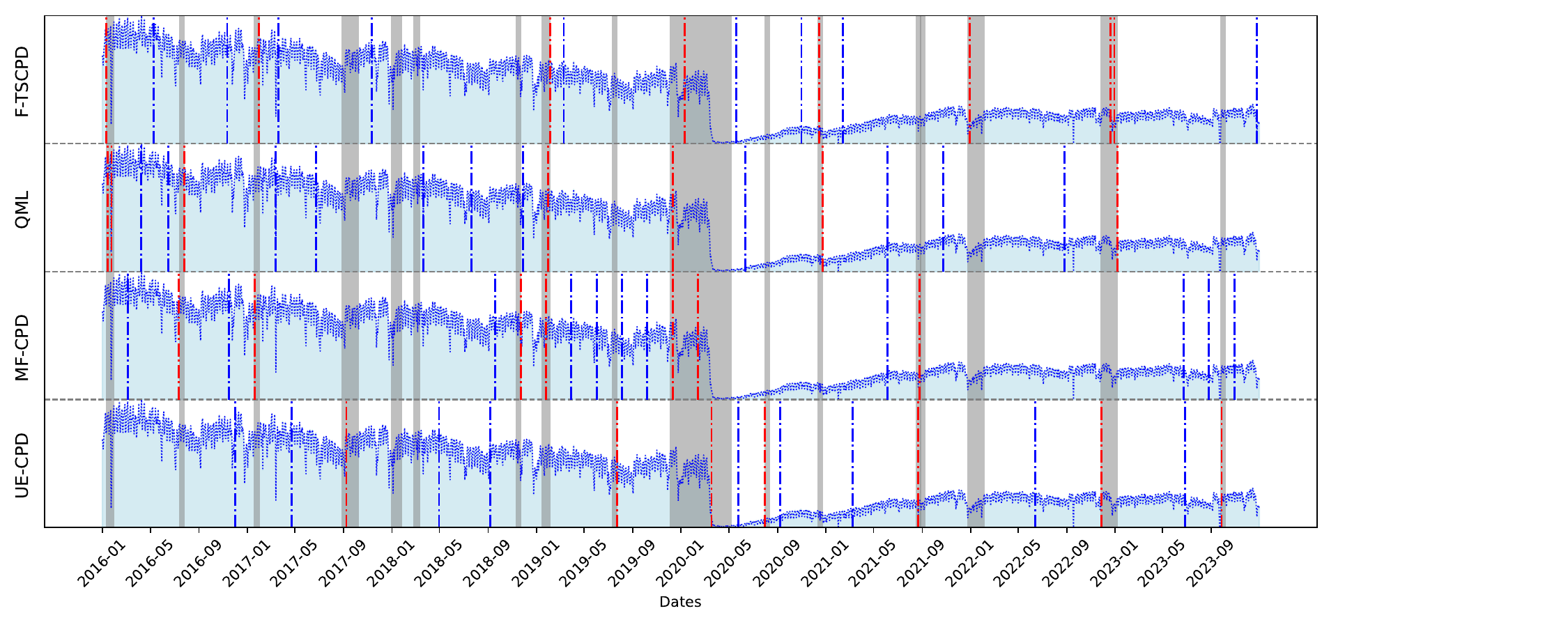}
    \caption{The changepoint detection results for the NYC Taxi Traffic Data. The blue and red dashed lines mark false and correct detections, respectively. The four sections, from top to bottom, correspond to four methods labeled on the left. The dotted curve shows the average trip volume, with shaded grey areas indicating NBER recession dates and Extreme weather periods.}
    \label{NYC_result}
\end{figure}

 As shown in Figure \ref{NYC_result}, our method and two alternative approaches successfully identify the NBER recession spanning February to April 2020, which coincides with the traffic shrinkage due to the COVID-19 lockdown. Table~\ref{Recall_precision_comparison} further shows that all four methods exhibit comparable performance, identifying five to six intervals, with our method attaining a higher precision score. Nevertheless, both precision and recall on this dataset are lower than those observed for other datasets. This reduced performance suggests that travel patterns are not determined solely by weather and economic conditions, but may also be influenced by other factors like infrastructural renovations, holidays, and seasonal activities.

\section{Conclusion}
\label{sec:conc}
\noindent 
In this study, we propose F-TSCPD, a novel methodology for the detection of changepoints in tensor sequence data with an inherent factor structure. The method provides a unified framework for estimating both the number and the locations of changepoints. We demonstrate that the F-TSCPD estimator retains consistency even under non-Gaussian assumptions, and we establish a sharper upper bound on the mis-localization error of the changepoints. Extensive simulation studies demonstrate the superiority of our proposed method. Applications to three real-world datasets show that it recovers changepoints closely aligned with NBER recessions in economic data and with extreme weather events in the taxi data. Together, these results highlight the strong potential of F-TSCPD as an analytical tool for changepoint detection in tensor sequence data. 

There are two main directions for future research. First, the proposed offline framework may be extended to an online tensor changepoint detection setting. In particular, the monitoring procedures developed for matrix-valued data in \citet{he2024online} may be extended to tensor settings by leveraging the mode-specific matricization of high-dimensional tensor observations. Second, the current analysis assumes the independence of the latent factors, and an important extension is to accommodate settings with weak temporal dependence.

\section*{Acknowledgments}
Jing's work is partially supported by the National Natural Science Foundation of China (Grant No. 12371290). Kong's work is partially supported by the National Natural Science Foundation of China (Grant No. 72342019, 12431009, 71971118), the Priority Academic Program Development of Jiangsu Higher Education Institutions (Statistics) and the Open Project of Joint Lab for Statistics and Finance of NAU (2025JLSF101).

\bibliography{NetRec_bb}
\bibliographystyle{chicago}

\end{document}